\documentclass[pdflatex,sn-nature]{sn-jnl}
\setcitestyle{super,open={},close={}}
\usepackage{graphicx}%
\usepackage{multirow}%
\usepackage{amsmath,amssymb,amsfonts}%
\usepackage{amsthm}%
\usepackage{mathrsfs}%
\usepackage[title]{appendix}%
\usepackage{xcolor}%
\usepackage{textcomp}%
\usepackage{manyfoot}%
\usepackage{booktabs}%
\usepackage{algorithm}%
\usepackage{algorithmicx}%
\usepackage{algpseudocode}%
\usepackage{listings}%
\usepackage{tabularx}
\usepackage{array}
\usepackage[normalem]{ulem}
\usepackage{multirow}
\usepackage{colortbl}

\theoremstyle{thmstyleone}%
\theoremstyle{thmstyletwo}%
\theoremstyle{thmstylethree}%
\AtBeginDocument{%
  }

\begin{document}

\title[Article Title]{Unified Reconstruction of Bare- and Normal-Mode Hamiltonians in Superconducting Quantum Circuits}

\author[1]{\fnm{Kehui} \sur{Yu}}
\equalcont{These authors contributed equally to this work.}
\author[1]{\fnm{Quan} \sur{Guan}}
\equalcont{These authors contributed equally to this work.}
\author*[1]{\fnm{Lijing} \sur{Jin}}\email{jinlijing@quantumsc.cn}

\affil[1]{Quantum Science Center of Guangdong-Hong Kong-Macao Greater Bay Area, Shenzhen, China}

\abstract{Reconstructing quantum Hamiltonians from physical device layouts is essential to predictive superconducting quantum processor design, particularly when capacitive and inductive interactions coexist and compete. Conventional normal-mode quantization leaves these individual coupling contributions implicit in collective electromagnetic modes. Here, we introduce Y-parameter-based energy participation ratio (Y-EPR), a unified framework that establishes a symplectic mapping between bare- and normal-mode representations through generalized capacitive and inductive energy participation ratios, including both self and cross contributions, extracted from the frequency-dependent multiport admittance. Y-EPR reconstructs linear bare-mode Hamiltonians with separately resolved capacitive and inductive couplings, retaining both excitation-conserving and counter-rotating interactions, and nonlinear normal-mode Hamiltonians incorporating Josephson nonlinearities. Through an integrated layout-to-Hamiltonian workflow, we resolve competing interactions in a hybrid-coupled qubit--resonator system, identify distinct conditions for internal exchange cancellation and residual qubit--qubit ZZ suppression in double-transmon couplers, and demonstrate system-level Hamiltonian reconstruction of a two-dimensional qubit grid, encompassing both full-system and subsystem-selective descriptions from a single reference electromagnetic dataset. Y-EPR thus provides a computational foundation for predictive Hamiltonian engineering and quantum electronic design automation in scalable superconducting quantum processors.}

\maketitle

\section{Introduction}

Superconducting quantum processors are rapidly advancing in both scale and architectural complexity, with landmark achievements in quantum computational advantage\cite{arute2019quantum,gao2025zuchongzhi} and quantum error correction below the surface-code threshold\cite{google2025quantum,he2025experimental}.  These advances call for increasingly predictive electromagnetic modeling to guide the physical design of quantum devices with tailored frequencies and interactions. As the number and connectivity of circuit elements increase, however, their individual properties and mutual interactions become increasingly intertwined through the collective electromagnetic response of the device. Establishing a quantitative connection between physical device layouts and bare- and normal-mode Hamiltonians is therefore essential to predictive superconducting quantum chip design.

This challenge becomes particularly pronounced in architectures that exploit multiple coupling mechanisms to engineer quantum interactions. Although capacitive coupling is widely employed in superconducting quantum circuits, combining it with Josephson-mediated inductive coupling introduces additional degrees of freedom for Hamiltonian engineering. In junction-based qubit readout \cite{wang2025longitudinal,beaulieu2026fast}, for example, destructive interference between capacitive and inductive coupling suppresses excitation exchange while preserving a substantial cross-Kerr interaction, enabling fast, high-fidelity readout with intrinsic Purcell protection. Similarly, the double-transmon coupler (DTC) \cite{goto2022double,campbell2023modular,li2024realization,inoue2026DTC,chan2026system} exploits the competition between capacitive and flux-tunable inductive interactions to realize tunable coupling for high-fidelity two-qubit gates. A defining characteristic of these hybrid-coupled architectures is that a weak net exchange interaction can emerge from the cancellation of much stronger individual coupling contributions, without necessarily suppressing nonlinear interactions. Predictive modeling of such circuits therefore requires not only the reconstruction of their collective quantum properties but also the quantitative resolution of the underlying coupling mechanisms.

Lumped-element circuit quantization\cite{devoret1995quantum,vool2017circuits,krantz2019quantum,gao2021practical,minev2021circuit,blais2021cqed}  provides a well-established theoretical foundation for constructing quantum Hamiltonians from known circuit parameters.
As superconducting circuits inevitably incorporate distributed electromagnetic structures and increasingly interact with complex electromagnetic environments, the construction of accurate equivalent circuit models directly from physical device layouts poses a significant challenge. Alternatively, 
Black-box quantization (BBQ)\cite{nigg2012black} and energy participation ratio (EPR) quantization\cite{minev2021energy} establish a connection between classical electromagnetic responses and quantum Hamiltonians, primarily within the normal-mode representation, where the underlying linear interactions remain implicit in the collective modes. The inductive energy participation ratio (IEPR)\cite{yu2024using} method extends energy participation analysis to bare-mode Hamiltonian reconstruction, with distinct formulations for purely capacitive and purely inductive coupling, but without a unified treatment of their coexistence. Multiport impedance approaches provide complementary routes to Hamiltonian modeling through equivalent-circuit synthesis\cite{solgun2015multiport,wassaf2024efficiently} or direct extraction of effective interactions in the dispersive regime\cite{solgun2019simple}. Topology-preserving circuit model extraction from hybrid admittance--impedance responses provides a complementary route for connecting electromagnetic characterization to physical circuit models~\cite{smitham2024reciprocal}. More recently, electromagnetic bare-mode coupling extraction has been systematically investigated using avoided crossings, energy participation ratio, induced electromotive forces, and impedance matrix analysis\cite{molavi2026extracting}, primarily targeting the net exchange interaction between bare modes. These developments motivate a unified Hamiltonian reconstruction framework that explicitly resolves competing capacitive and inductive interactions in a specified bare-mode representation while consistently capturing Josephson nonlinearities in the normal-mode representation.

Here, we introduce the Y-parameter-based energy participation ratio (Y-EPR) framework, which unifies the reconstruction of linear bare-mode and nonlinear normal-mode Hamiltonians from the electromagnetic response of superconducting quantum circuits. The key theoretical advance is to generalize energy participation beyond individual circuit elements to their mutual interactions in both the capacitive and inductive sectors. These generalized self and cross EPRs, extracted from the frequency-dependent multiport admittance matrix $\mathbf{Y}(\omega)$, establish a quantitative link between collective electromagnetic modes and the underlying circuit coordinates. Building on this connection, we develop a symplectic formulation that relates the bare- and normal-mode representations for arbitrary combinations of capacitive and inductive coupling within an effective circuit description. The resulting reconstruction resolves individual coupling contributions rather than merely their net exchange interaction, retaining both excitation-conserving and counter-rotating terms without a perturbative treatment of the linear coupling. The same formulation provides access to junction zero-point phase fluctuations, enabling the incorporation of the full Josephson nonlinearity within the retained normal-mode space. Moreover, the port-resolved nature of the admittance representation allows Hamiltonians to be reconstructed selectively for circuit subsystems while accounting for the electromagnetic influence of the surrounding network.

We consolidate these theoretical developments into an integrated layout-to-Hamiltonian workflow and investigate its capabilities across superconducting circuit architectures of increasing complexity. 
A hybrid-coupled qubit--resonator system provides an elementary setting for reconstructing competing linear coupling contributions and benchmarking the associated nonlinear interaction. 
The study of flux-tunable DTC architectures reveals how competing capacitive and inductive interactions govern internal exchange cancellation and residual qubit--qubit $ZZ$ suppression.
Finally, a $3\times3$ two-dimensional qubit grid illustrates the system-level capabilities of Y-EPR, enabling full-system and subsystem-selective Hamiltonian reconstruction from a common electromagnetic characterization through multiport admittance analysis and reduction technique.
Taken together, these developments establish Y-EPR as a unified framework for translating complex electromagnetic structures into physically interpretable quantum Hamiltonians.

\section{Results}

\subsection{Y-EPR framework for bare- and normal-mode Hamiltonian reconstruction} 
\label{sec:Y-EPR}

\begin{figure*}
    \centering
    \includegraphics[width=\linewidth]{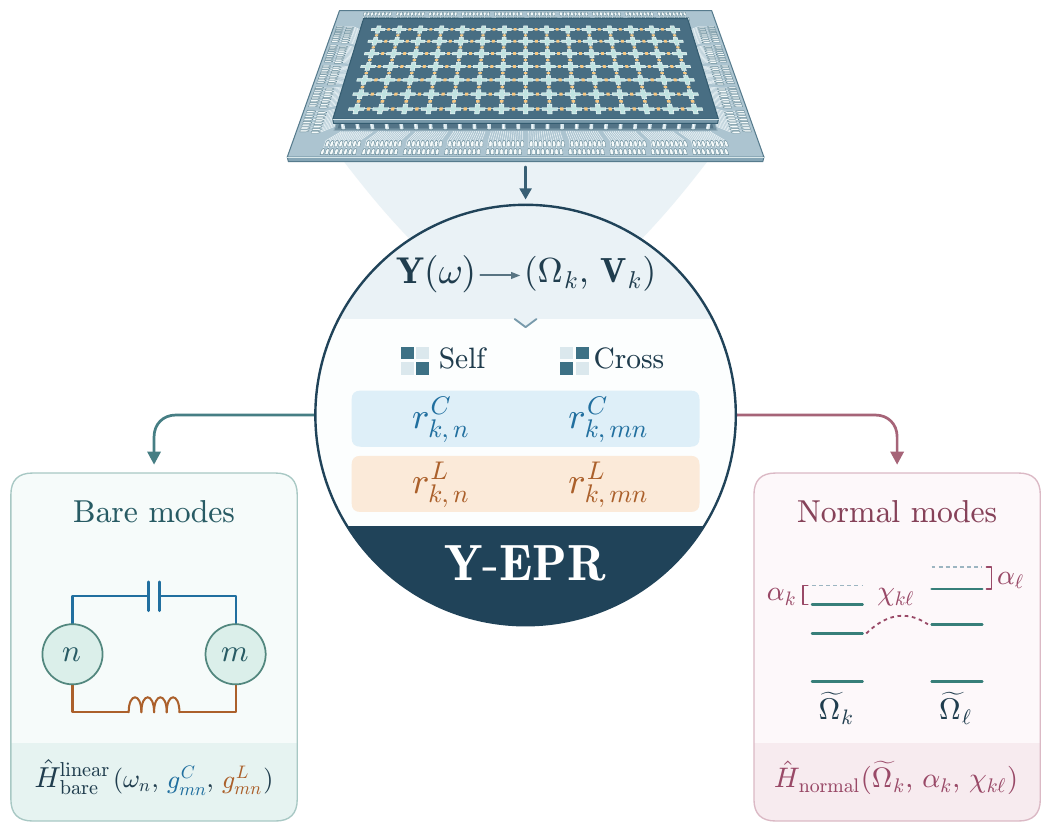}
    \caption{\textbf{Conceptual framework of Y-EPR.} Y-EPR reconstructs the linear bare-mode and nonlinear normal-mode Hamiltonians of superconducting quantum circuits from their electromagnetic admittance response. Central to the framework are the generalized capacitive and inductive energy participation ratios, including both self and cross contributions, extracted from $\mathbf{Y}(\omega)$, its frequency derivative, and the corresponding modal voltage vectors $\mathbf{V}_k$. These EPRs, together with the normal-mode frequencies and modal sign factors, enable the reconstruction of bare-mode frequencies and coupling strengths as well as Josephson-induced nonlinear interactions.}
    \label{fig:Y-EPR}
\end{figure*}

The conceptual framework of Y-EPR is illustrated in Fig.~\ref{fig:Y-EPR}. Y-EPR provides a unified method to reconstruct the linear bare-mode and nonlinear normal-mode Hamiltonians of superconducting quantum circuits from the classical electromagnetic response of their physical layouts. At the heart of the framework is a generalized formulation of energy participation ratios (EPRs) that encompasses both self and cross contributions in the capacitive and inductive sectors. Extracted from the frequency-dependent multiport admittance matrix $\mathbf{Y}(\omega)$ obtained through driven-modal full-wave electromagnetic simulations, these EPRs quantify how the energy of each collective electromagnetic mode is distributed among the underlying circuit degrees of freedom and their interactions. Together with the normal-mode frequencies and relative modal signs, the EPRs enable the construction of a symplectic transformation that bridges the bare-mode and normal-mode representations. This formulation not only resolves the individual capacitive and inductive coupling channels but also provides access to the Josephson-induced nonlinear interactions within a common theoretical framework. By retaining both excitation-conserving and counter-rotating interactions, Y-EPR accommodates purely capacitive, purely inductive, and hybrid capacitive--inductive interactions across a broad range of coupling regimes without invoking the rotating-wave approximation or requiring a perturbative treatment of the linear coupling.

We first establish the Y-EPR formulation for linearized superconducting quantum circuits and subsequently extend it to incorporate Josephson nonlinearities. For a superconducting circuit with an arbitrary combination of capacitive and inductive interactions, the quadratic Hamiltonian in the bare-mode representation is given by $\hat{H}^{\mathrm{linear}}_{\mathrm{bare}}=\hat{\boldsymbol{Q}}^{T}\boldsymbol{C}^{-1}\hat{\boldsymbol{Q}}/2+\hat{\boldsymbol{\Phi}}^{T}\boldsymbol{L}^{-1}\hat{\boldsymbol{\Phi}}/2$, where $\hat{\boldsymbol{Q}}$ and $\hat{\boldsymbol{\Phi}}$ are the conjugate charge and flux vectors, respectively, and $\boldsymbol{C}^{-1}$ and $\boldsymbol{L}^{-1}$ denote the inverse capacitance and inverse inductance matrices. Introducing dimensionless canonical variables and explicitly separating the diagonal and off-diagonal contributions, we express the linear bare-mode Hamiltonian in terms of the bare-mode frequencies and coupling strengths as follows (we set $\hbar=1$ throughout this work):
\begin{align}
\label{ham_bare}
\hat{\tilde{H}}^{\rm linear}_{\rm{bare}}&= \frac{1}{2} \sum_n \omega_n \left( \hat{\tilde{Q}}^2_n + \hat{\tilde{\Phi}}^2_n \right)+ \sum_{m\neq n} \left(g_{mn}^C \hat{\tilde{Q}}_m \hat{\tilde{Q}}n -g_{mn}^L \hat{\tilde{\Phi}}_m \hat{\tilde{\Phi}}_n \right),
\end{align}
where the dimensionless flux and charge operators satisfy the canonical commutation relations $[\hat{\tilde{\Phi}}_m,\hat{\tilde{Q}}_n]=i\delta_{mn}$. The parameter $\omega_n$ denotes the bare-mode frequency associated with the $n$-th circuit degree of freedom, while $g_{mn}^C$ and $g_{mn}^L$ represent the capacitive and inductive coupling strengths between bare modes $m$ and $n$, respectively.

In full-wave electromagnetic simulations, the bare-mode parameters are not generally available as direct observables, irrespective of whether an eigenmode or driven-modal electromagnetic solver is employed. Instead, the electromagnetic simulations provide the normal-mode frequencies $\Omega_k$ and the corresponding normal-mode Hamiltonian in the linear regime:
\begin{align}
\label{ham_normal}
\hat{\tilde{H}}^{\rm linear}_{\rm{normal}}= \frac 12 \sum_k \Omega_k \left[ (\hat{\tilde{Q}}^\prime_k)^2 + (\hat{\tilde{\Phi}}^\prime_k)^2 \right].
\end{align}

Next, the central task is therefore to reconstruct the bare-mode parameters from quantities obtained in the normal-mode representation. This requires a quantitative mapping between the two representations and, in particular, a relation between the circuit-level Hamiltonian in Eq.~\eqref{ham_bare} and the normal-mode description. Constructing this inverse mapping is non-trivial. As noted in Ref.~\citenum{nigg2012black}, “determining the bare Hamiltonian parameters, in terms of which these models are defined, is cumbersome and requires iterating between experiment and theory.”

The Y-EPR method addresses this problem by introducing energy participation ratios that provide the quantities required to construct the symplectic transformation between the normal-mode and bare-mode representations. We distinguish between self EPRs and cross EPRs. The self EPRs characterize the energy participation of individual elements, whereas the cross EPRs characterize the coupling energy between distinct elements:
\begin{align}
\label{EPR}
r^{L}_{k,n} &= \frac{U^{L}_{k,n}}{U^{L}_{k}}, \quad
r^{C}_{k,n} = \frac{U^{C}_{k,n}}{U^{C}_{k}}, \quad
r^{L}_{k,mn} = \frac{U^{L}_{k,mn}}{U^{L}_{k}}, \quad
r^{C}_{k,mn} = \frac{U^{C}_{k,mn}}{U^{C}_{k}},
\end{align}
where $U^{L}_{k,n}$ and $U^{C}_{k,n}$ denote the inductive and capacitive energies stored in element $n$, respectively; $U^{L}_{k,mn}$ and $U^{C}_{k,mn}$ denote the corresponding inductive and capacitive coupling energies between elements $m$ and $n$; and $U^{L}_{k}$ and $U^{C}_{k}$ denote the total inductive and capacitive energies of the system, respectively. All these quantities are evaluated with normal mode $k$ excited.

The bare-mode frequencies and coupling strengths can be reconstructed from the self EPRs, together with the normal-mode frequencies and modal sign factors $s^{C(L)}_{k,n}$, through what we term the \textit{self-EPR method}. The resulting analytical expressions are derived in Sec.~\ref{sec:linear_derivation} and summarized below:
\begin{align} \label{eq:bare}
\omega_n
&=
\sqrt{
\sum_k r^{L}_{k,n}\Omega_k^2
} =
\sqrt{
\sum_k r^{C}_{k,n}\Omega_k^2
},\nonumber\\
g_{mn}^L
&= 
-\frac{\sum_k s^{C}_{k,m}s^{C}_{k,n}\sqrt{
r^{C}_{k,m}r^{C}_{k,n}
}\Omega_k^2}{2\sqrt{\omega_m \omega_n}},\nonumber\\
g_{mn}^C
&= 
\frac{\sum_k s^{L}_{k,m}s^{L}_{k,n}\sqrt{
r^{L}_{k,m}r^{L}_{k,n}
}\Omega_k^2}{2\sqrt{\omega_m \omega_n}}.
\end{align}

The normal-mode frequencies $\Omega_k$ entering the above expressions are determined from the resonance condition $\det[\mathbf{Y}(\Omega_k)]=0$ in the lossless approximation, where the frequency-dependent multiport admittance matrix $\mathbf{Y}(\omega)$ is obtained from driven-modal full-wave electromagnetic simulations. To resolve the capacitive and inductive contributions, we adopt a local lumped-element approximation around each normal-mode frequency $\Omega_k$, in which the admittance is represented as $\mathbf{Y}(\omega)\simeq \rm j\omega\mathbf{C}(\Omega_k)+\mathbf{L}^{-1}(\Omega_k)/(\rm j\omega)$ ($\rm j=\sqrt{-1}$ denotes the imaginary unit), with the effective capacitance and inverse-inductance matrices treated as locally frequency independent. The self and cross EPRs, together with the corresponding modal sign factors, are then determined from $\mathbf{Y}(\Omega_k)$, its null vectors, and the frequency derivative $\left.\partial\mathbf{Y}/\partial\omega\right|_{\omega=\Omega_k}$, as detailed in Sec.~\ref{section:EPRs_Y}. Unlike conventional EPR and IEPR approaches\cite{minev2021energy,yu2024using}, which primarily rely on inductive energy participation, Y-EPR explicitly resolves both the self and cross contributions in the capacitive and inductive sectors. This generalized energy participation analysis enables the separate reconstruction of capacitive and inductive coupling strengths within a unified Hamiltonian formulation.

We next express the linear bare-mode Hamiltonian, i.e., Eq.~\eqref{ham_bare}, in second-quantized form by introducing the annihilation and creation operators through $\hat{\tilde{\Phi}}_n=(\hat{a}_n+\hat{a}_n^\dagger)/\sqrt{2}$ and $\hat{\tilde{Q}}_n=(\hat{a}_n-\hat{a}_n^\dagger)/(\rm j\sqrt{2})$. Omitting the constant zero-point energy, the Hamiltonian becomes
\begin{align}
\label{ham_bare_2ndQ}
\hat{H}_{\mathrm{bare}}^{\mathrm{linear}}
=
\sum_n \omega_n \hat{a}_n^\dagger\hat{a}_n
+
\sum_{m\neq n}
\left[
\frac{g_{mn}^{\Delta}}{2}
\left(
\hat{a}_m^\dagger\hat{a}_n+
\hat{a}_m\hat{a}_n^\dagger
\right)
-
\frac{g_{mn}^{\Sigma}}{2}
\left(
\hat{a}_m^\dagger\hat{a}_n^\dagger+
\hat{a}_m\hat{a}_n
\right)
\right],
\end{align}
where $g_{mn}^{\Delta}=g_{mn}^{C}-g_{mn}^{L}$ and $g_{mn}^{\Sigma}=g_{mn}^{C}+g_{mn}^{L}$ denote the excitation-conserving (exchange) and excitation-nonconserving (counter-rotating) coupling strengths, respectively. The relative magnitudes and signs of the capacitive and inductive contributions determine whether the two interaction channels interfere constructively or destructively. Alternatively, the coupling strengths can be reconstructed using the \textit{cross-EPR method}, which expresses the excitation-conserving and counter-rotating interactions in terms of dimensionless coupling coefficients:
\begin{align}
\label{eq:gDleta_gSum}
g_{mn}^{\Delta}
&=\bar{r}_{mn}^{\Delta}\sqrt{\omega_m\omega_n},
\qquad
g_{mn}^{\Sigma}
=\bar{r}_{mn}^{\Sigma}\sqrt{\omega_m\omega_n},
\end{align}
where $\bar{r}_{mn}^{\Delta(\Sigma)}=\left\langle r_{k,mn}^{\Delta(\Sigma)}\right\rangle_k$, with the mode-resolved coefficients given by
\begin{align}
r_{k,mn}^{\Delta(\Sigma)}
=\frac{1}{2}\left[
\frac{s^C_{k,m}s^C_{k,n}r^C_{k,mn}}
{\sqrt{r^C_{k,m}r^C_{k,n}}}
\pm
\frac{s^L_{k,m}s^L_{k,n}r^L_{k,mn}}
{\sqrt{r^L_{k,m}r^L_{k,n}}}
\right],
\end{align}
with the upper (lower) sign corresponding to $\Delta$ ($\Sigma$). The coefficients $\bar{r}_{mn}^{\Delta}$ and $\bar{r}_{mn}^{\Sigma}$ characterize the respective coupling strengths normalized by the geometric mean of the two bare-mode frequencies. While the mode-resolved coefficients are identical across normal modes in the frequency-independent lumped-element limit, modal averaging accounts for variations arising from the frequency dependence of realistic electromagnetic responses, as detailed in Sec.~\ref{sec:linear_derivation}. The \textit{self-EPR method} and \textit{cross-EPR method} provide two complementary routes to linear bare-mode Hamiltonian reconstruction, both retaining excitation-conserving and counter-rotating interactions without invoking the rotating-wave approximation (RWA) or requiring a perturbative treatment of the linear coupling. 
Both reconstruction methods are validated in Appendix~\ref{sec:verification} against exact analytical results for hybrid-coupled  lumped-element circuits across different detuning and hybridization regimes and against independent exchange-coupling estimates obtained from avoided-crossing analysis of full-wave electromagnetic spectra for realistic device layouts under resonant conditions.

Having established the reconstruction of the linear bare-mode Hamiltonian, we further extend Y-EPR to incorporate Josephson nonlinearities in the normal-mode representation. The key connection between the linear electromagnetic response and the nonlinear quantum Hamiltonian is provided by the zero-point phase fluctuations across the Josephson junctions. Using the symplectic transformation established in the linear regime, the quantum phase fluctuation across junction $i$ can be expressed as $\hat{\phi}_i=\sum_k\lambda_{ik}(\hat{a}'_k+\hat{a}'^{\dagger}_k)$, where $\lambda_{ik}$ denotes the dimensionless zero-point phase fluctuation associated with normal mode $k$. These coefficients, together with the Josephson energies and equilibrium phases, enable the reconstruction of the nonlinear Hamiltonian from the same admittance-derived modal information used in the linear analysis. Rather than restricting the nonlinear treatment to a low-order expansion of the Josephson potential, we retain its full contribution beyond the quadratic terms already incorporated into the linearized Hamiltonian. The resulting multimode Hamiltonian can be numerically diagonalized to determine the dressed energy spectrum, from which the nonlinear-corrected transition frequencies, self-Kerr coefficients, and cross-Kerr coefficients are extracted. When the relevant low-energy spectrum admits an occupation-diagonal description with negligible higher-order occupation-dependent interactions, these parameters define an effective normal-mode Kerr Hamiltonian,
$\hat{H}_{\mathrm{normal}}^{\mathrm{eff}}=\sum_k\left(\widetilde{\Omega}_k\hat{a}'^{\dagger}_k\hat{a}'_k+\frac{\alpha_k}{2}\hat{a}'^{\dagger}_k\hat{a}'^{\dagger}_k\hat{a}'_k\hat{a}'_k\right)+\sum_{k<l}\chi_{kl}\hat{a}'^{\dagger}_k\hat{a}'_k\hat{a}'^{\dagger}_l\hat{a}'_l$.
This formulation also recovers the conventional quartic Kerr expressions in the appropriate perturbative regime, as detailed in Sec.~\ref{section:nonlinear}. 
Together, the linear and nonlinear formulations provide complementary Hamiltonian representations derived from a common electromagnetic characterization: the bare-mode representation resolves the underlying capacitive and inductive coupling mechanisms, whereas the normal-mode representation captures the nonlinear spectral properties. 

\begin{table*}[!htbp]
\caption{Representative approaches to electromagnetic Hamiltonian
modeling and the unified Y-EPR framework.
BBQ, black-box quantization;
EPR, energy participation ratio;
IEPR, inductive EPR;
LOM, lumped-oscillator method;
Y-EPR, Y-parameter-based EPR.}
\label{tab:method_comparison}

\centering
\begingroup

\definecolor{yeprblue}{HTML}{194A70}
\definecolor{yeprpale}{HTML}{EDF4F8}
\definecolor{yeprrule}{HTML}{CED7DE}
\definecolor{yeprhead}{HTML}{F1F3F5}

\small
\setlength{\tabcolsep}{5pt}
\renewcommand{\arraystretch}{1.15}
\setlength{\extrarowheight}{1.5pt}

\renewcommand{\tabularxcolumn}[1]{m{#1}}

\newcommand{\ymethod}[2]{%
    \textbf{#1}\cite{#2}%
}

\newcommand{\yadvance}[1]{%
    \textcolor{yeprblue}{\textbf{#1}}%
}

\newcommand{\ygroup}[1]{%
    \begin{tabular}[c]{%
        >{\raggedright\arraybackslash}m{0.235\textwidth}
        >{\raggedright\arraybackslash}m{0.390\textwidth}
    }
    #1
    \end{tabular}%
}

\begin{tabularx}{\textwidth}{
    >{\raggedright\arraybackslash}m{0.235\textwidth}
    >{\raggedright\arraybackslash}m{0.390\textwidth}
    >{\columncolor{yeprpale}\centering\arraybackslash}X
}

\toprule

\rowcolor{yeprhead}
\textbf{Representative approaches}
&
\textbf{Principal contributions}
&
\cellcolor{yeprpale}\yadvance{Y-EPR (this work)}
\\

\midrule


\multicolumn{2}{@{}l@{}}{
    \ygroup{
        \ymethod{BBQ}{nigg2012black}
        &
        Impedance-based normal-mode quantization
        \\[3pt]

        \ymethod{EPR}{minev2021energy}
        &
        Participation-based quantization and dissipation
    }
}
&
\yadvance{Unified reconstruction}\par
\vspace{5pt}
$\begin{gathered}
    \hat{H}_{\mathrm{bare}}^{\mathrm{linear}}\\[4pt]
    \hat{H}_{\mathrm{normal}}^{\mathrm{nonlinear}}
\end{gathered}$
\\[2pt]

\arrayrulecolor{yeprrule}
\midrule


\multicolumn{2}{@{}l@{}}{
    \ygroup{
        \ymethod{IEPR}{yu2024using}
        &
        Bare-mode reconstruction and basis transformation
        \\[3pt]

        \ymethod{Molavi et al.}{molavi2026extracting}
        &
        Four cross-validated bare-mode coupling
        extraction methods
    }
}
&
\yadvance{Resolved couplings}\par
\vspace{5pt}
$\begin{gathered}
    g^C_{mn},\quad g^L_{mn}\\[2pt]
    \downarrow\\[2pt]
    g^\Delta_{mn},\quad g^\Sigma_{mn}
\end{gathered}$
\\[2pt]

\midrule


\multicolumn{2}{@{}l@{}}{
    \ygroup{
        \ymethod{LOM}{minev2021circuit}
        &
        Modular circuit modeling;
        nonperturbative renormalization
        \\[3pt]

        \ymethod{Solgun and DiVincenzo}{solgun2015multiport}
        &
        Multiport Brune synthesis and quantization
        \\[3pt]

        \ymethod{Smitham and Houck}{smitham2024reciprocal}
        &
        Flux--charge symmetric quantization,
        decomposition, and model extraction
    }
}
&
\yadvance{Generalized EPRs}\par
\vspace{5pt}
{\footnotesize Self}\par
\vspace{2pt}
$r^C_{k,n},\quad r^L_{k,n}$\par
\vspace{5pt}
{\footnotesize Cross}\par
\vspace{2pt}
$r^C_{k,mn},\quad r^L_{k,mn}$
\\[2pt]

\midrule


\multicolumn{2}{@{}l@{}}{
    \ygroup{
        \ymethod{Solgun et al.}{solgun2019simple}
        &
        Impedance formulas for dispersive exchange,
        drive, and Purcell decay
        \\[3pt]

        \ymethod{Wassaf}{wassaf2024efficiently}
        &
        Rational-impedance synthesis and
        modular Hamiltonian modeling
    }
}
&
\yadvance{Reusable admittance}\par
\vspace{5pt}
{\footnotesize Flux-dependent update}\par
\vspace{2pt}
$\mathbf Y_{\mathrm{ref}}\!
    \to\!\mathbf Y(\omega,\Phi_{\mathrm{ext}})$\par
\vspace{5pt}
{\footnotesize Subsystem reduction}\par
\vspace{2pt}
$\mathbf Y\to\mathbf Y_{\mathrm{eff}}$
\\[2pt]

\arrayrulecolor{black}
\midrule


\rowcolor{yeprpale}
\multicolumn{3}{c}{
    \rule{0pt}{15pt}
    \yadvance{Unified by generalized EPRs and symplectic mapping}
}
\\[3pt]

\bottomrule

\end{tabularx}
\endgroup
\end{table*}

Table~\ref{tab:method_comparison} situates Y-EPR within the landscape of electromagnetic Hamiltonian modeling, highlighting complementary developments in circuit quantization, bare-mode reconstruction, circuit synthesis, and effective interaction modeling. The unifying feature of Y-EPR is the generalized energy participation formulation and its associated symplectic mapping, which connect the underlying coupling mechanisms to the collective nonlinear properties within a common theoretical framework. Combined with the flexibility of multiport admittance updating and reduction, this formulation enables a consistent Hamiltonian description across operating configurations and levels of circuit abstraction.

Building upon this theoretical foundation, we further establish a systematic layout-to-Hamiltonian workflow (Sec.~\ref{sec:workflow}),  integrating full-wave electromagnetic simulation, admittance-based modal analysis, and quantum Hamiltonian reconstruction. 
In the following subsections, Secs.~\ref{sec:QR}--\ref{sec:grid_app}, we demonstrate the capabilities
of Y-EPR through three representative superconducting circuit architectures of increasing complexity: a hybrid-coupled qubit--resonator system, a flux-tunable double-transmon coupler, and an interconnected two-dimensional qubit grid. These studies illustrate how the framework resolves competing coupling mechanisms, characterizes flux-dependent linear and nonlinear interactions, and reconstructs full-system and subsystem-selective coupling networks. Throughout these application studies, the bare-mode coupling strengths are reconstructed using the \textit{cross-EPR method}.

\subsection{Resolving competing interactions in a hybrid-coupled qubit–resonator system}
\label{sec:QR}

As a first application of Y-EPR, we consider a qubit--resonator readout architecture featuring hybrid capacitive--inductive coupling\cite{beaulieu2026fast,wang2025longitudinal}, in which the design objective is to suppress excitation exchange while maintaining a substantial cross-Kerr interaction. The near cancellation of two much stronger coupling contributions provides a stringent test of Hamiltonian reconstruction: resolving the individual interaction channels in the bare-mode representation while quantitatively capturing the surviving nonlinear interaction in the normal-mode representation.

\begin{figure}[ht]
    \centering
    \includegraphics[width=1\linewidth]{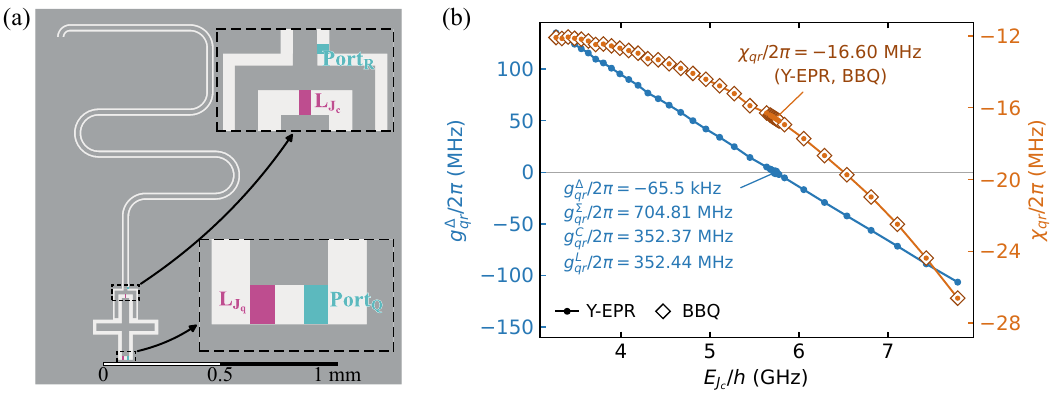}
    \caption{\textbf{Hybrid capacitive--inductive coupling in a junction-based qubit--resonator readout system.} (a) Electromagnetic layout showing the qubit and coupling Josephson junctions, represented by $L_{J_q}$ and $L_{J_c}$, together with the two simulation ports, Port\_Q and Port\_R. (b) Exchange coupling strength $g_{qr}^{\Delta}/2\pi$ (blue, left axis) and cross-Kerr coefficient $\chi_{qr}/2\pi$ (orange, right axis) as functions of the coupling-junction Josephson energy $E_{J_c}/h$. The solid curves represent Y-EPR results, while the open diamonds denote black-box quantization (BBQ) results for the cross-Kerr interaction. At the highlighted operating point, the exchange coupling is nearly canceled, with $|g_{qr}^{\Delta}|/2\pi=65.5~\mathrm{kHz}$, while a substantial cross-Kerr interaction of $\chi_{qr}/2\pi=-16.6~\mathrm{MHz}$ is retained.}
    \label{fig:QR}
\end{figure}

Fig.~\ref{fig:QR}(a) presents the electromagnetic layout adapted from the experimental implementation in Ref.~\citenum{beaulieu2026fast}, comprising a transmon qubit coupled to a meandering coplanar-waveguide resonator through parallel capacitive and Josephson-junction channels. The interaction Hamiltonian takes the form $\hat{H}_{\mathrm{int}}=J_{qr}\hat{n}_q\hat{n}_r-E_{J_c}\cos(\hat{\varphi}_q-\hat{\varphi}_r)$, where $J_{qr}$ denotes the capacitive interaction energy, $E_{J_c}$ is the Josephson energy of the coupling junction, and $\hat{n}_{q(r)}$ and $\hat{\varphi}_{q(r)}$ are the Cooper-pair number and superconducting phase operators of the qubit (resonator), respectively. The quadratic contribution of the coupling Josephson potential generates an inductive interaction channel, whereas its higher-order contributions give rise to nonlinear interactions. For electromagnetic characterization, the two Josephson junctions are linearized about their zero-phase equilibrium configurations and represented by inductances $L_{J_i}=\varphi_0^2/E_{J_i}$, where $\varphi_0=\Phi_0/(2\pi)$ and $i\in\{q,c\}$. Two lumped ports associated with the qubit and resonator coordinates provide the corresponding $2\times2$ admittance matrix $\mathbf{Y}(\omega)$.

Following the general formulation established in Sec.~\ref{sec:Y-EPR}, the linear interaction in the bare-mode representation can be expressed as
\begin{align}
\hat{H}_{\mathrm{int}}^{\mathrm{linear}}
=&\;g_{qr}^{\Delta}\left(\hat{a}_q^\dagger\hat{a}_r+\hat{a}_q\hat{a}_r^\dagger\right)
-g_{qr}^{\Sigma}\left(\hat{a}_q^\dagger\hat{a}_r^\dagger+\hat{a}_q\hat{a}_r\right),
\label{eq:qr_linear_interaction}
\end{align}
where $g_{qr}^{\Delta}=g_{qr}^{C}-g_{qr}^{L}$ and $g_{qr}^{\Sigma}=g_{qr}^{C}+g_{qr}^{L}$ are the excitation-conserving and counter-rotating coupling coefficients, respectively. The exchange-cancellation condition, $g_{qr}^{C}=g_{qr}^{L}$, therefore imposes a balance between two physically distinct interaction channels rather than requiring either contribution to be individually small. Importantly, this condition suppresses the excitation-conserving interaction without necessarily eliminating the counter-rotating terms or the higher-order Josephson contributions.

We apply the Y-EPR workflow described in Sec.~\ref{sec:workflow} to characterize the evolution of these interactions as $E_{J_c}$ is varied while the device geometry and qubit Josephson energy $E_{J_q}$ remain fixed. Details of the electromagnetic modeling are provided in Appendix~\ref{sec:EMsetup}. As shown in Fig.~\ref{fig:QR}(b), the reconstructed exchange coupling changes sign as the inductive contribution is varied relative to its capacitive counterpart. At the highlighted operating point, both $|g_{qr}^{C}|/2\pi$ and $|g_{qr}^{L}|/2\pi$ are approximately $352~\mathrm{MHz}$, whereas the residual exchange coupling is $65.5~\mathrm{kHz}$. 

Despite the near cancellation of the excitation-conserving interaction $g_{qr}^{\Delta}$, the counter-rotating coupling remains substantial, i.e., $g_{qr}^{\Sigma}/2\pi=704.81~\mathrm{MHz}$, renormalizing the normal-mode frequencies and zero-point phase fluctuations. This highlights the importance of resolving the individual coupling mechanisms when engineering near-cancellation regimes. From the same admittance-derived modal information, we reconstruct the junction zero-point phase fluctuations and evaluate the cross-Kerr interaction in the normal-mode representation,
\begin{align}
\hat{H}_{\mathrm{cross\text{-}Kerr}}
=\chi_{qr}\hat{a}'^{\dagger}_q\hat{a}'_q\hat{a}'^{\dagger}_r\hat{a}'_r,
\label{eq:qr_cross_kerr}
\end{align}
where $\hat{a}'_{q(r)}$ denotes the annihilation operator of the qubit-like (resonator-like) normal mode. The cross-Kerr coefficients obtained from Y-EPR and black-box quantization (BBQ) exhibit close agreement throughout the parameter sweep, yielding $\chi_{qr}/2\pi=-16.6~\mathrm{MHz}$ at the selected near-cancellation point. The substantial dispersive interaction retained in this regime is consistent with the operating principle of junction-based readout.

The significance of this application lies in the complementary information provided by the two Hamiltonian representations. While the agreement with BBQ establishes the consistency of the nonlinear characterization, the reconstructed bare-mode parameters identify the physical balance responsible for exchange cancellation. Y-EPR thus connects the underlying coupling mechanisms to the resulting interactions within a common electromagnetic description. In the following subsection, we extend this interaction-resolved characterization to a flux-tunable multimode architecture, where the balance between capacitive and inductive interactions becomes an in situ control parameter.

\subsection{Coupling cancellation and tunability in double-transmon coupler architectures}
\label{sec:DTC}

We next consider a double-transmon coupler architecture\cite{goto2022double,campbell2023modular,li2024realization,li2025CSDTC,tiwari2026DTC,inoue2026DTC,chan2026system}, in which capacitive and flux-dependent inductive couplings are tuned to cancel the internal exchange interaction.  Here, we use Y-EPR to reconstruct the flux-dependent energy spectrum, extract the internal exchange and effective qubit--qubit ZZ interactions, and investigate how inter-node capacitance shifts their respective suppression conditions. We also examine the spatial electromagnetic field distributions at different flux biases to show how mode profiles vary with the coupling.

\begin{figure*}[htbp]
    \centering
    \includegraphics[width=\textwidth]{figures/DTC.pdf}
    \caption{\textbf{Y-EPR characterization of double-transmon coupler (DTC) architectures based on the electromagnetic layout of Ref.~\citenum{li2024realization}.} Unless otherwise specified, $C^{\mathrm{add}}_{\mathrm{c}_3\mathrm{c}_4}=2\,\mathrm{fF}$, which is the additional capacitance in parallel with the shared junction $L_{J34}$.
    (a) Electromagnetic layout showing the node ports and linearized inductances of the Josephson junctions.
    (b) Four single-excitation transition energies relative to the ground state, calculated with the full Josephson potential. The lower two branches are predominantly qubit-like, while the upper two exhibit common- and differential-mode character of the DTC. Avoided crossings indicate hybridization between the coupler modes and between qubit- and coupler-like modes.
    (c) Internal coupler exchange $g^\Delta_{\mathrm{c}_3\mathrm{c}_4}/2\pi$ (left axis, blue) and qubit--qubit ZZ interaction $\chi_{\mathrm{q}_1\mathrm{q}_2}/2\pi$ (right axis, orange). 
    Y-EPR predictions (solid) are benchmarked against conventional circuit-QED modeling for the exchange coupling (dotted) and BBQ approach for the ZZ interaction (dashed).
    (d) Dependence of the exchange (solid) and ZZ (dash-dotted) interactions on the added capacitance $C^{\mathrm{add}}_{\mathrm{c}_3\mathrm{c}_4}=2$, $15$, and $28.9\,\mathrm{fF}$. Vertical dashed lines indicate the interpolated exchange-cancellation biases, squares mark the corresponding signed ZZ values, and circles identify the sampled flux points with the smallest ZZ magnitudes.
    As the capacitance increases, the exchange-cancellation biases shift to $\Phi_{\mathrm{ext}}/\Phi_0=0.3095$, $0.2253$, and $0.005748$, with corresponding $\chi_{\mathrm{q}_1\mathrm{q}_2}/2\pi$ values of $-3.88$, $-11.10$, and $-19.12\,\mathrm{kHz}$. The minimum sampled ZZ magnitudes are $3.88$, $8.05$, and $10.04\,\mathrm{kHz}$ at $\Phi_{\mathrm{ext}}/\Phi_0=0.31$, $0.244$, and $0.15$, respectively.
    (e) Reconstructed electric-field magnitude of a selected coupler-dominated mode at $\Phi_{\mathrm{ext}}/\Phi_0=0$ (exchange on) and $\Phi_{\mathrm{ext}}/\Phi_0=0.3095$ (near exchange off), displayed using a common logarithmic color scale. The corresponding normalized exchange coefficients, expressed using the dimensionless ratio $r^\Delta_{d,\mathrm{c}_3\mathrm{c}_4}$, are also indicated.}
    \label{fig:DTC}
\end{figure*}

Fig.~\ref{fig:DTC}(a) presents the full electromagnetic layout adapted from the experimental implementation in Ref.~\citenum{li2024realization}, comprising two transmon qubits, $\mathrm{q}_1$ and $\mathrm{q}_2$, interconnected through two intermediate transmons, $\mathrm{c}_3$ and $\mathrm{c}_4$. The two coupler junctions to ground and their shared Josephson junction form a superconducting loop threaded by an external flux $\Phi_{\mathrm{ext}}$. The electromagnetic model retains the surrounding conductors and distributed capacitor pads to account for their contributions to the circuit response. To examine the influence of inter-node capacitive coupling, an additional capacitance $C^{\mathrm{add}}_{\mathrm{c}_3\mathrm{c}_4}$ is introduced in parallel with the shared junction, with a reference value of $2~\mathrm{fF}$. The corresponding four-node circuit Hamiltonian is
\begin{equation}
\hat H =
2e^2\hat{\boldsymbol n}^{T}\mathbf C^{-1}\hat{\boldsymbol n}
-\sum_{i=1}^{4}E_{Ji}\cos\hat\varphi_i
-E_{J34}\cos\left(\hat\varphi_3-\hat\varphi_4-2\pi \frac{\Phi_{\mathrm{ext}}}{\Phi_0}\right),
\label{eq:DTC_charge_H}
\end{equation}
where $\hat{\boldsymbol n}=(\hat n_1,\hat n_2,\hat n_3,\hat n_4)^T$ and $\hat\varphi_i$ denote the Cooper-pair number operators and node phase operators, respectively, with indices $i=1,2,3,4$ corresponding to $\mathrm{q}_1$, $\mathrm{q}_2$, $\mathrm{c}_3$, $\mathrm{c}_4$. Here, $\mathbf C$ is the capacitance matrix, and $E_{Ji}$ and $E_{J34}$ are the Josephson energies of the junctions to ground and the shared junction, respectively.
In conventional circuit-QED modeling, the Josephson energies are specified as input parameters, while the capacitance matrix is extracted from electrostatic simulations. In contrast, Y-EPR reconstructs the bare- and normal-mode Hamiltonian parameters directly from the frequency-dependent multi-port admittance matrix.

We apply the Y-EPR workflow described in Sec.~\ref{sec:workflow} to the Qubit-DTC-Qubit layout to characterize the properties presented in Fig.~\ref{fig:DTC}(b)–(e). Notably, the external flux modifies the equilibrium phase configuration of the superconducting loop and, consequently, the effective linear inductances of its three Josephson junctions, as determined by the local curvature of their respective Josephson potentials. We assume that the distributed capacitive and inductive responses arising from the layout geometry are independent of external flux. Hence, the flux-dependent admittance matrix can be reconstructed by subtracting the junction inductive contributions at the reference bias (here, zero flux) and replacing them with those evaluated at other target flux points. This allows the admittance response across different flux biases to be obtained from a single full-wave electromagnetic simulation for a fixed capacitance configuration, without repeating the simulation at each operating point.
The derivation of the effective Josephson inductances and the admittance-reconstruction procedure are provided in Appendix~\ref{sec:DTC_app}.

We first reconstruct the flux-dependent energy spectrum, retaining the full Josephson nonlinearity. Fig.~\ref{fig:DTC}(b) shows the four single-excitation transitions, comprising two predominantly qubit-like branches at lower frequencies and two predominantly coupler-like branches at higher frequencies near zero flux. For a symmetric DTC, the latter can be approximately identified as common (in-phase) and differential (out-of-phase) modes, distinguished by their respective suppression and enhancement of phase fluctuations across the shared Josephson junction. Consequently, the differential mode is more sensitive to the flux-dependent Josephson inductance of the shared junction, whereas the common mode exhibits a comparatively weak flux dependence, arising primarily from changes in the effective inductances of the junctions to ground. As the external flux is varied, the two coupler-like branches undergo an avoided crossing, while additional avoided crossings with the qubit-like branches indicate qubit–coupler hybridization. These flux-dependent spectral features provide insight into the underlying coupling mechanisms and establish the basis for analyzing the exchange-cancellation condition and the effective qubit–qubit ZZ interaction.

Fig.~\ref{fig:DTC}(c) presents the flux-dependent internal exchange coupling between the two coupler transmons and the effective qubit–qubit ZZ interaction extracted using Y-EPR. The internal exchange coupling vanishes near $\Phi_{\mathrm{ext}}/\Phi_0=0.31$, close to the avoided crossing between the common- and differential-mode-like branches in Fig.~\ref{fig:DTC}(b). The magnitude of ZZ interaction exhibits a local minimum near this flux bias and a pronounced enhancement in the region of stronger qubit–coupler hybridization. To validate these results, we benchmark the internal exchange coupling against conventional circuit-QED modeling and the ZZ interaction against the BBQ approach, obtaining close agreement in both cases. The small discrepancy in the exchange coupling is attributed to differences between the electromagnetic solvers used in Y-EPR and circuit QED methods. In exchange coefficient benchmark, we use the relation $g^\Delta_{\mathrm{c}_3\mathrm{c}_4}=g^C_{\mathrm{c}_3\mathrm{c}_4}-g^L_{\mathrm{c}_3\mathrm{c}_4}$. For ZZ coupling benchmark, Y-EPR and BBQ use the same electromagnetic model but different port configurations: Y-EPR employs a four-port admittance matrix, whereas BBQ uses five lumped ports connected in parallel with the Josephson junctions. 

Capacitively shunted DTCs have been used for zero-bias idling with suppressed residual ZZ coupling and high-fidelity two-qubit gates\cite{li2025CSDTC,inoue2026DTC}. We therefore investigate how an additional shunt capacitance $C^{\mathrm{add}}_{\mathrm{c}_3\mathrm{c}_4}$ across the shared Josephson junction affects the coupling characteristics. Fig.~\ref{fig:DTC}(d) shows the Y-EPR predictions for the internal exchange coupling and effective qubit--qubit ZZ interaction as the shunt capacitance is varied. Increasing the shunt capacitance strengthens the capacitive contribution relative to the inductive contribution, shifting the exchange-cancellation point toward zero flux. However, the residual ZZ interaction at the exchange-cancellation point increases in magnitude, while the flux separation between the exchange-cancellation point and the ZZ-minimizing bias becomes larger. These results highlight the distinct conditions for suppressing the internal exchange coupling and minimizing the effective qubit--qubit ZZ interaction.

Beyond the spectral and coupling characteristics discussed above, Y-EPR also provides a complementary spatial perspective on interaction tunability by extracting the electromagnetic field distributions. The modal voltage eigenvectors are converted into relative power assignments and phases for coherent excitation of the lumped ports, as detailed in Appendix~\ref{sec:EMsetup}. 
As shown in Fig.~\ref{fig:DTC}(e), the coupler-dominated mode $d$, identified by tracking the zero-flux differential mode, undergoes a pronounced spatial redistribution with increasing external flux. While its field distribution spans both coupler nodes at zero flux, it becomes predominantly localized on the $\mathrm{q}2$–$\mathrm{c}4$ side near the exchange-cancellation point ($\Phi_{\mathrm{ext}}/\Phi_0=0.3095$). This redistribution coincides with a substantial suppression of the normalized exchange coupling, quantified by the dimensionless ratio: $r^\Delta_{\mathrm{c}_3\mathrm{c}_4}=g^\Delta_{\mathrm{c}_3\mathrm{c}_4}/\sqrt{\omega_{\mathrm{c}_3}\omega_{\mathrm{c}_4}}$, where $g^\Delta_{\mathrm{c}_3\mathrm{c}_4}$ denotes the exchange coupling between the two coupler bare modes and $\omega_{\mathrm{c}_3}$ and $\omega_{\mathrm{c}_4}$ are their respective bare-mode frequencies. 
Between these two flux biases, the mode resolved ratio $r^\Delta_{d,\mathrm{c}_3\mathrm{c}_4}$ decreases in magnitude from approximately $7.865\times10^{-2}$ to $1.952\times10^{-5}$, corresponding to a suppression factor of $4.028\times10^3$. Together, the field localization and normalized exchange strength provide complementary spatial and quantitative signatures of interaction control within the Y-EPR framework.

Overall, the DTC study demonstrates the ability of Y-EPR to characterize flux-dependent superconducting circuits by reconstructing the multiport admittance response across different flux biases from a single reference full-wave electromagnetic simulation. By resolving the competing capacitive and inductive coupling contributions, Y-EPR reveals the distinct conditions for internal exchange cancellation and residual ZZ suppression, offering insights into coupler design and operating-point optimization. 

\subsection{System-level Hamiltonian reconstruction of a DTC-based two-dimensional qubit grid}
\label{sec:grid_app}

Moving from individual coupling elements to interconnected quantum circuits requires Hamiltonian descriptions at two complementary levels: a full-system description that resolves the underlying physical interactions throughout the circuit, and a subsystem description that captures the effective interactions among selected circuit elements. Here, using a flux-tunable two-dimensional qubit grid as a representative architecture, we demonstrate the capability of Y-EPR to reconstruct both descriptions across different operating configurations from a common electromagnetic characterization.

\begin{figure*}[htbp]
    \centering
    \includegraphics[width=0.9\linewidth]{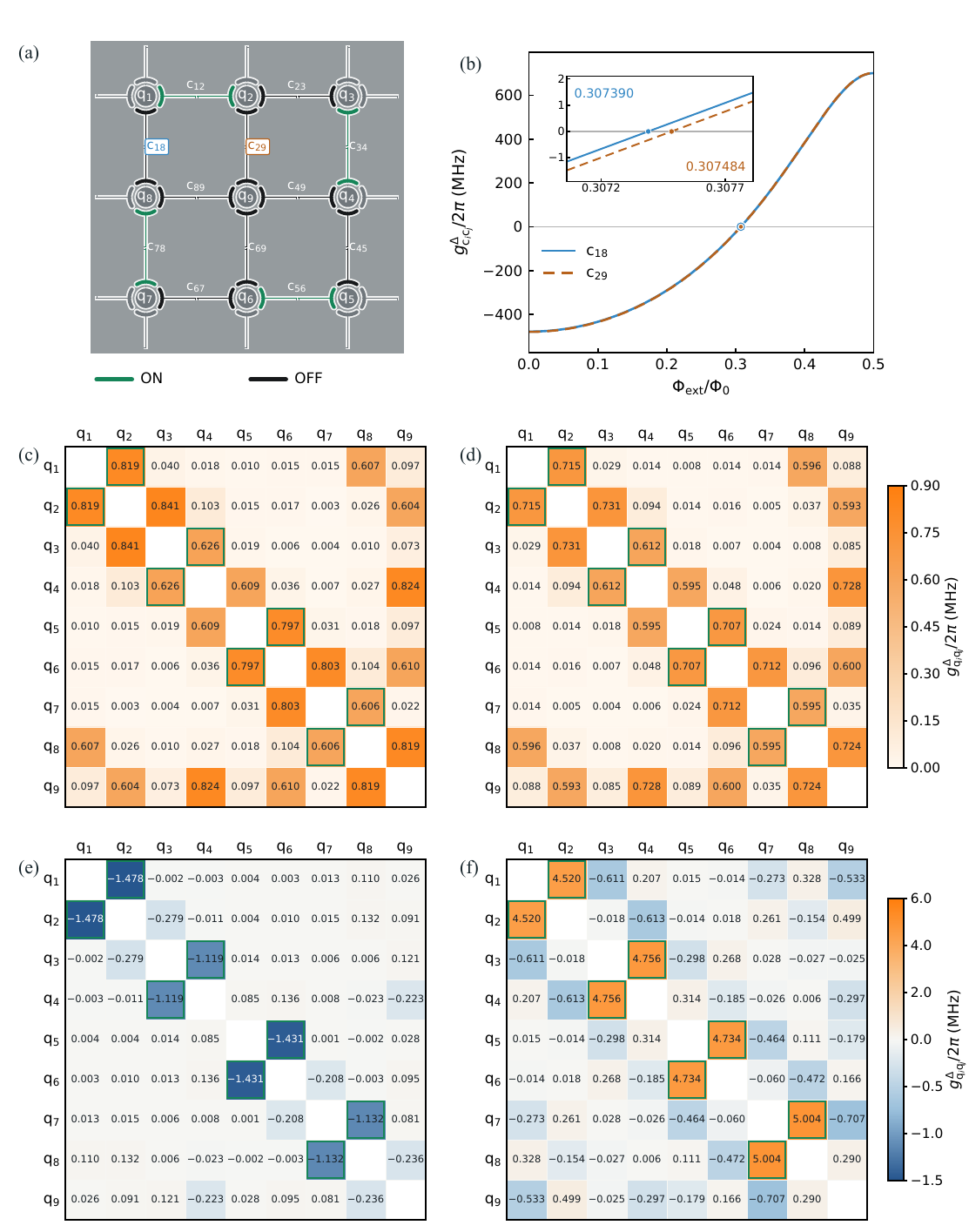}
    \caption{\textbf{System-level Hamiltonian reconstruction of a two-dimensional qubit grid.}
    (a) Electromagnetic layout of a $3\times3$ qubit grid comprising nine qubits and twelve DTCs, with the four activated coupling links highlighted in green.
    (b) Flux-dependent internal exchange coupling of two representative DTCs, $c_{18}$ and $c_{29}$, corresponding to corner--edge and edge--center links, respectively. The inset resolves their closely spaced exchange-cancellation biases.
    (c,d) Direct qubit--qubit exchange coupling matrices $\mathbf{g}^{\Delta}_{QQ}$ obtained from the reconstructed full-system Hamiltonian comprising 33 bare modes.
    (e,f) Effective qubit--qubit exchange coupling matrices $\mathbf{g}^{\Delta,\mathrm{eff}}_{QQ}$ reconstructed from the reduced nine-port admittance.
    Panels (c,e) and (d,f) correspond to activated-DTC biases of $\Phi_{\mathrm{ext}}/\Phi_0=0$ and $0.5$, respectively, with the remaining DTCs held at their nominal off-state biases. All matrix entries in (c--f) represent the corresponding exchange coupling coefficients divided by $2\pi$, in units of MHz.}
    \label{fig:grid}
\end{figure*}

Fig.~\ref{fig:grid}(a) presents the electromagnetic layout of a $3\times3$ DTC-based qubit grid comprising nine qubits interconnected by twelve DTCs. The eight peripheral qubits are labeled $q_1$ through $q_8$ in clockwise order, with $q_9$ located at the center. The DTC connecting qubits $q_i$ and $q_j$ is denoted by $c_{ij}$, with its constituent transmon nodes labeled $c_{ija}$ and $c_{ijb}$. Assigning individual lumped ports to the 9 qubits and 24 coupler nodes yields a $33\times33$ frequency-dependent admittance matrix $\mathbf{Y}(\omega)$, providing a common electromagnetic representation of the entire qubit--coupler network.

To illustrate Hamiltonian reconstruction under different flux configurations, we selectively activate four DTCs connecting the qubit pairs $(q_1,q_2)$, $(q_3,q_4)$, $(q_5,q_6)$, and $(q_7,q_8)$, targeting four interacting pairs with suppressed exchange interactions elsewhere in the grid. Following the approach established in Sec.~\ref{sec:DTC}, we determine the nominal off-state biases from two representative qubit--DTC--qubit subsystems corresponding to corner--edge ($c_{18}$) and edge--center ($c_{29}$) links. As shown in Fig.~\ref{fig:grid}(b), their internal exchange-cancellation biases are $\Phi_{\mathrm{ext}}/\Phi_0=0.307390$ and $0.307484$, respectively. We consider two operating configurations in which the four activated DTCs are biased at $\Phi_{\mathrm{ext}}/\Phi_0=0$ and $0.5$, respectively, while the remaining DTCs are held at their nominal off-state biases. For the fixed device layout, the corresponding 33-port admittance matrices are reconstructed from a single reference electromagnetic dataset by updating the flux-dependent Josephson inductive contributions. Details of the electromagnetic modeling are provided in Appendix~\ref{sec:EMsetup}.

Applying Y-EPR to the full admittance matrix yields the complete linear bare-mode Hamiltonian within the retained 33-mode circuit representation, specified by the bare-mode frequencies $\omega_n$ and the full capacitive and inductive coupling matrices $\mathbf{g}^{C}_{\mathrm{full}}$ and $\mathbf{g}^{L}_{\mathrm{full}}$. The complete reconstruction results are presented in Appendix~\ref{sec:full_bareParameters}. From these two coupling matrices, both the excitation-conserving and counter-rotating interactions throughout the network can be directly determined. To illustrate the system-level interaction structure, we focus here on the exchange coupling matrix $\mathbf{g}^{\Delta}_{\mathrm{full}}=\mathbf{g}^{C}_{\mathrm{full}}-\mathbf{g}^{L}_{\mathrm{full}}$, which can be partitioned as
\begin{equation}
\mathbf{g}^{\Delta}_{\mathrm{full}}
=
\begin{pmatrix}
\mathbf{g}^{\Delta}_{QQ} & \mathbf{g}^{\Delta}_{QC}\\
\mathbf{g}^{\Delta}_{CQ} & \mathbf{g}^{\Delta}_{CC}
\end{pmatrix},
\label{eq:g_full}
\end{equation}
where $Q$ and $C$ denote the qubit and coupler sectors, respectively. The diagonal blocks $\mathbf{g}^{\Delta}_{QQ}$ and $\mathbf{g}^{\Delta}_{CC}$ describe interactions within the qubit and coupler sectors, while the off-diagonal blocks $\mathbf{g}^{\Delta}_{QC}$ and $\mathbf{g}^{\Delta}_{CQ}$ characterize their mutual interactions. This full-system reconstruction provides simultaneous access to both intended and parasitic coupling channels throughout the interconnected circuit, rather than restricting the analysis to selected devices or isolated coupling elements.

As an illustration of the full-system description, Figs.~\ref{fig:grid}(c,d) present the direct qubit--qubit exchange coupling matrices $\mathbf{g}^{\Delta}_{QQ}$ for the two operating configurations. The dominant entries correspond to nearest-neighbor qubit pairs, with $g^\Delta_{q_iq_j}/(2\pi)$ ranging from approximately $0.59$ to $0.84$ MHz. The spatial hierarchy of these interactions is largely preserved across the two flux configurations, reflecting their predominantly geometry-defined character.

The full-system Hamiltonian resolves the underlying physical coupling network, but an effective description restricted to the qubit coordinates must also incorporate the interactions mediated by the couplers. To obtain this complementary description, we employ the multiport admittance reduction developed in Appendix~\ref{sec:admittance_reduction}. Eliminating the 24 coupler port variables under the condition of zero external current injection at these ports yields the reduced nine-port admittance matrix
$\mathbf{Y}_{\mathrm{eff}}(\omega)
=
\mathbf{Y}_{QQ}(\omega)
-
\mathbf{Y}_{QC}(\omega)
\mathbf{Y}_{CC}^{-1}(\omega)
\mathbf{Y}_{CQ}(\omega)$.
The Schur-complement term incorporates the frequency-dependent linear electromagnetic influence of the entire coupler network into the retained qubit coordinates. Although the reduced admittance preserves the linear terminal response, it may contain additional resonances associated with the eliminated degrees of freedom. Within the validity of a frequency-independent effective circuit description, we apply Y-EPR to $\mathbf{Y}_{\mathrm{eff}}(\omega)$, retaining the normal modes relevant to the qubit subsystem, to reconstruct the effective linear nine-qubit Hamiltonian. Importantly, all pairwise effective interactions are obtained within a common subsystem Hamiltonian, rather than through independent two-port reductions.

Figs.~\ref{fig:grid}(e,f) present the reconstructed effective qubit--qubit exchange coupling matrices $\mathbf{g}^{\Delta,\mathrm{eff}}_{QQ}$. Whereas the direct coupling matrices in Figs.~\ref{fig:grid}(c,d) largely preserve their spatial hierarchy across the two operating configurations, the effective coupling matrices exhibit a pronounced flux dependence, with the dominant interactions concentrated within the four selected qubit pairs. The contrast between these two descriptions reveals the role of coupler-mediated interactions in reshaping the effective interaction network within a fixed physical layout. Y-EPR thus provides a physically interpretable connection between the underlying coupling structure of the interconnected circuit and its externally tunable effective interactions.

More broadly, this application demonstrates two complementary capabilities of Y-EPR at the system level: reconfigurability across circuit operating conditions and selectivity over the circuit degrees of freedom retained in the Hamiltonian description. By integrating flux-dependent admittance updating with multiport admittance reduction, both capabilities are realized from a single reference electromagnetic dataset, without requiring dedicated full-wave simulations for each flux configuration or subsystem selection. This flexibility establishes a unified computational basis for system-level Hamiltonian engineering in interconnected superconducting quantum circuits.

\subsection{Discussion}

The central contribution of Y-EPR is a unified framework for Hamiltonian reconstruction that encompasses different circuit representations, coupling mechanisms, and interaction regimes. Within this framework, the linear bare-mode and nonlinear normal-mode Hamiltonians are derived from the same electromagnetic characterization and provide complementary descriptions of the quantum circuit. The linear formulation treats purely capacitive, purely inductive, and hybrid capacitive--inductive interactions within a common formalism, without relying on the rotating-wave approximation or a perturbative treatment of the linear coupling. It is therefore applicable across a broad range of interaction regimes, from dispersive to near-resonant and resonant coupling. This generality is particularly relevant to superconducting quantum circuits in which multiple coupling mechanisms coexist and different interaction regimes may be accessed within a single architecture. Rather than requiring distinct reconstruction methods for different physical scenarios, Y-EPR allows the Hamiltonian representation and the level of approximation to be chosen according to the physical problem of interest.

Two practical advantages of Y-EPR arise from its multiport admittance formulation: \emph{port-based addressability} and \emph{computational flexibility}. Port-based addressability establishes an explicit correspondence between electromagnetic ports and selected circuit degrees of freedom, providing direct access to individual circuit coordinates even when the electromagnetic modes are strongly hybridized across an interconnected network. Combined with multiport admittance reduction, this feature enables targeted Hamiltonian reconstruction of selected subsystems while retaining the linear electromagnetic influence of the surrounding circuit. Computational flexibility, in turn, arises from the reusability of the electromagnetic representation: a single reference admittance dataset can support Hamiltonian reconstruction for different subsystem selections and, when parameter variations are confined to explicitly represented Josephson inductances, different operating configurations. Together with the natural parallelizability of driven-modal simulations across frequency points and port excitations, these advantages make Y-EPR particularly attractive for systematic Hamiltonian characterization and iterative design of superconducting quantum processors with increasing size and connectivity.

The validity of Y-EPR is governed by the adequacy of the effective circuit representation and the completeness of the retained mode space. For stable, lossless lumped-element circuits with frequency-independent circuit matrices and a complete set of circuit coordinates and normal modes, the linear reconstruction is exact. For distributed electromagnetic structures, however, the separation of capacitive and inductive contributions relies on a local effective approximation around each normal-mode frequency. Substantial frequency dispersion or hybridization with modes outside the retained representation may consequently limit the accuracy of a frequency-independent reconstructed Hamiltonian. In the nonlinear regime, retaining the full Josephson potential avoids an a priori truncation at a particular nonlinear order, although numerical accuracy remains subject to convergence with respect to mode selection and Hilbert-space truncation.

A broader implication of Y-EPR is the prospect of moving from fragmented parameter extraction toward unified electromagnetic characterization of superconducting quantum devices. Current design workflows typically combine eigenmode, electrostatic, magnetostatic, and driven-modal simulations to characterize different device properties. Y-EPR takes a step toward consolidating these tasks by providing a common electromagnetic basis for determining qubit and resonator frequencies, capacitive and inductive coupling strengths, and nonlinear interactions. 
Extending the multiport formulation to incorporate control and readout ports, realistic termination conditions, and dissipative responses, together with complementary developments in driven Hamiltonian and port-induced decoherence modeling~\cite{lu2026systematic}, could bring intrinsic interactions, external control, and dissipation within a unified modeling framework. 
Such a unified approach would be particularly useful to quantum electronic design automation (Q-EDA)~\cite{wu2025qeda,shanto2024squadds,feldmeier2026layout,zhao2025edaq,eriksson2025automated}, where electromagnetic simulations must ultimately inform quantum-level design decisions. 
By translating physical device layouts into quantitative and physically interpretable quantum Hamiltonians, Y-EPR can serve as a physics-based modeling engine for closed-loop quantum hardware design, particularly within emerging AI-agent-assisted frameworks for automated device design, verification, and optimization.

\section{Methods}
\subsection{Reconstruction of the linear bare-mode parameters}
\label{sec:linear_derivation}

Consider a superconducting quantum device described by $n$ independent circuit degrees of freedom, such as node fluxes and their conjugate charges, coupled through capacitive and inductive interactions. In the linearized regime, obtained by expanding the circuit potential to second order about a stable equilibrium, the Hamiltonian takes the quadratic form
\begin{align}
\hat{H}_{\rm bare}^{\rm linear} =
\frac{1}{2}
\left(
\hat{\boldsymbol{Q}}^{T}
\boldsymbol{C}^{-1}
\hat{\boldsymbol{Q}}
+
\hat{\boldsymbol{\Phi}}^{T}
\boldsymbol{L}^{-1}
\hat{\boldsymbol{\Phi}}
\right).
\label{eq:H_bare}
\end{align}
where $\hat{\boldsymbol{Q}}^{T}=(\hat Q_1,\ldots,\hat Q_n)$ and $\hat{\boldsymbol{\Phi}}^{T}=(\hat\Phi_1,\ldots,\hat\Phi_n)$ are the charge and flux operators, respectively, and $\boldsymbol{C}^{-1}$ and $\boldsymbol{L}^{-1}$ are the inverse capacitance and inductance matrices.

To express the Hamiltonian in dimensionless canonical variables, we introduce the diagonal impedance matrix $\boldsymbol{Z}=\operatorname{diag}(Z_1,\ldots,Z_n)$ and define
$\hat{\tilde{\boldsymbol{Q}}}=\boldsymbol{Z}^{1/2}\hat{\boldsymbol{Q}}$,
$\hat{\tilde{\boldsymbol{\Phi}}}=\boldsymbol{Z}^{-1/2}\hat{\boldsymbol{\Phi}}$.
Here,  the characteristic impedance is defined as $Z_n=\sqrt{{(\boldsymbol C^{-1})_{nn}}/
{(\boldsymbol L^{-1})_{nn}}}$.
This transformation preserves the canonical commutation relations,
$[\hat{\tilde{\Phi}}_m,\hat{\tilde Q}_n]= [\hat{\Phi}_m,\hat Q_n]=i\delta_{mn}$. Then, the Hamiltonian becomes
\begin{align}
\hat{\tilde H}_{\rm bare}^{\rm linear}=
\frac{1}{2}
\left(
\hat{\tilde{\boldsymbol{Q}}}^{T}
\boldsymbol{K}^{C}
\hat{\tilde{\boldsymbol{Q}}}
+
\hat{\tilde{\boldsymbol{\Phi}}}^{T}
\boldsymbol{K}^{L}
\hat{\tilde{\boldsymbol{\Phi}}}
\right),
\label{bareHam:dimensionless}
\end{align}
where $\boldsymbol{K}^{C}=
\boldsymbol{Z}^{-1/2}
\boldsymbol{C}^{-1}
\boldsymbol{Z}^{-1/2}$
and
$\boldsymbol{K}^{L}=
\boldsymbol{Z}^{1/2}
\boldsymbol{L}^{-1}
\boldsymbol{Z}^{1/2}$.
Both matrices have dimensions of angular frequency. The diagonal elements of the two quadratic forms are chosen to coincide, defining the bare-mode frequencies:
$\omega_n= \boldsymbol{K}^C_{nn} =\boldsymbol{K}^L_{nn}= \sqrt{
(\boldsymbol C^{-1})_{nn}
(\boldsymbol L^{-1})_{nn}
}$. The off-diagonal elements define the capacitive and inductive coupling coefficients, $g^C_{mn}= {K^C_{mn}}/{2}$,
$g^L_{mn}=-{K^L_{mn}}/{2}$, for $m\neq n$. These definitions provide a circuit-coordinate representation in which the diagonal terms specify the bare frequencies, while the off-diagonal terms encode the capacitive and inductive interactions. In realistic devices, distributed electromagnetic effects can make the capacitance and inductance matrices frequency dependent. A frequency-independent quadratic Hamiltonian provides an effective description of the retained modes. Evaluating the electromagnetic response at a single frequency generally captures only part of the coupled circuit’s modal dynamics. Reconstructing the bare-mode frequencies and couplings therefore draws on the full set of relevant normal modes and their participation in the chosen circuit coordinates.

To establish the connection between the bare-mode Hamiltonian and the normal-mode information that can be obtained from electromagnetic simulation, we introduce the phase-space vector
$\hat{\boldsymbol R}^{T}=(\hat{\tilde{\boldsymbol{\Phi}}}^{T},
\hat{\tilde{\boldsymbol Q}}^{T})$. Eq.~\eqref{bareHam:dimensionless} can then be written as
\begin{align}
\hat{\tilde H}_{\rm bare}^{\rm linear}=\frac{1}{2}
\hat{\boldsymbol R}^{T}
\begin{pmatrix}
\boldsymbol K^L & \boldsymbol 0\\
\boldsymbol 0 & \boldsymbol K^C
\end{pmatrix}
\hat{\boldsymbol R}.
\end{align}
We next introduce a linear canonical transformation, $\hat{\boldsymbol R}=\boldsymbol M\hat{\boldsymbol R}'$, where
$\hat{\boldsymbol R}'^{T} =(\hat{\tilde{\boldsymbol{\Phi}}}'^{T},
\hat{\tilde{\boldsymbol Q}}'^{T})$
collects the normal-mode flux and their conjugate charge. The transformed Hamiltonian is
\begin{align}
\hat{\tilde H}_{\rm normal}^{\rm linear}=
\frac{1}{2}
\hat{\boldsymbol R}'^{T}
\begin{pmatrix}
\boldsymbol K'^L & \boldsymbol 0\\
\boldsymbol 0 & \boldsymbol K'^C
\end{pmatrix}
\hat{\boldsymbol R}',
\end{align}
where the normal-mode representation satisfies $\boldsymbol K'^L = \boldsymbol K'^C = \operatorname{diag}(\Omega_1,\ldots,\Omega_n)$.
Here, $\Omega_k$ denotes the angular frequency of the system's $k$-th normal mode.
Because the bare and normal-mode Hamiltonians contain no flux-charge cross terms, we seek a block-diagonal transformation of the form
$\boldsymbol M =
\begin{pmatrix}
\boldsymbol M^L & \boldsymbol 0\\
\boldsymbol 0 & \boldsymbol M^C
\end{pmatrix}.
\label{matrixM}$
The transformation of the quadratic forms then gives
$(\boldsymbol M^L)^T
\boldsymbol K^L
\boldsymbol M^L
=\boldsymbol K'^L$,
$(\boldsymbol M^C)^T
\boldsymbol K^C
\boldsymbol M^C
=\boldsymbol K'^C$.
Consequently, the bare-mode matrices can be reconstructed as
$\boldsymbol K^L=
[(\boldsymbol M^L)^T]^{-1}
\boldsymbol K'^L
(\boldsymbol M^L)^{-1}$,
$\boldsymbol K^C=
[(\boldsymbol M^C)^T]^{-1}
\boldsymbol K'^C
(\boldsymbol M^C)^{-1}$.
The transformation must also preserve the canonical commutation relations. Accordingly, $\boldsymbol M$ is symplectic:
$\boldsymbol M^T
\boldsymbol J
\boldsymbol M =
\boldsymbol J$,
with
$\boldsymbol J =
\begin{pmatrix}
\boldsymbol 0 & \boldsymbol I\\
-\boldsymbol I & \boldsymbol 0
\end{pmatrix}$,
where $\boldsymbol I$ is the $n\times n$ identity matrix. For the block-diagonal form in $\boldsymbol M$, the symplectic condition implies
$(\boldsymbol M^L)^T\boldsymbol M^C =
\boldsymbol (M^C)^T \boldsymbol M^L
=\boldsymbol I$. Using these identities, the bare-mode matrices can equivalently be expressed as
\begin{align}
\boldsymbol K^L
=
\boldsymbol M^C
\boldsymbol K'^L
(\boldsymbol M^C)^T, \quad
\boldsymbol K^C
=
\boldsymbol M^L
\boldsymbol K'^C
(\boldsymbol M^L)^T.
\end{align}
It follows that the bare-mode frequencies and coupling coefficients can be reconstructed directly from the normal-mode frequencies and the corresponding transformation matrices:
\begin{align}
\omega_n
&=
\sum_k
(\boldsymbol M^C_{nk})^2\Omega_k =
\sum_k
(\boldsymbol M^L_{nk})^2\Omega_k,
\nonumber\\
g^L_{mn}
&= -
\frac{1}{2}
\sum_k
\boldsymbol M^C_{mk}
\boldsymbol M^C_{nk}
\Omega_k,
\nonumber\\
g^C_{mn}
&=
\frac{1}{2}
\sum_k
\boldsymbol M^L_{mk}
\boldsymbol M^L_{nk}
\Omega_k.
\label{result:bare}
\end{align}

Thus, once the normal-mode frequencies and the transformation matrices are known, the complete set of bare-mode parameters can be recovered. The remaining task is to determine $\boldsymbol M^L$ and $\boldsymbol M^C$ from quantities accessible in full-wave electromagnetic simulation. In the Y-EPR framework, these matrices are reconstructed using the energy participation ratios derived from the frequency-dependent admittance matrix $\boldsymbol Y(\omega)$.

The energy participation ratio was introduced for superconducting quantum circuits in Ref.~\citenum{minev2021energy} to quantify the participation of local nonlinear elements in the inductive energy of electromagnetic eigenmodes. In the Y-EPR framework, we extend this concept by introducing four types of EPRs: self-inductive, self-capacitive, cross-inductive, and cross-capacitive EPRs. Unlike conventional EPR extraction based on eigenmode simulations, the Y-EPR approach determines these quantities from the admittance matrix $\boldsymbol{Y}(\omega)$ obtained through driven-modal electromagnetic simulations. The four EPRs are defined in Eq.~\eqref{EPR}. By expressing the energy contributions in terms of the bare-mode and normal-mode Hamiltonians, Eqs.~\eqref{ham_bare} and \eqref{ham_normal}, respectively, we obtain the following expressions for the self EPRs:
\begin{align}
r^L_{k,n}
&=
\frac{
\langle \psi_k |
\frac{\omega_n}{2}
\hat{\tilde{\Phi}}_n^2
| \psi_k \rangle
}{
\langle \psi_k |
\frac{\Omega_k}{2}
(\hat{\tilde{\Phi}}'_k)^2
| \psi_k \rangle
}
=
\frac{\omega_n}{\Omega_k}
\left(M^L_{nk}\right)^2,
\nonumber\\
r^C_{k,n}
&=
\frac{
\langle \psi_k |
\frac{\omega_n}{2}
\hat{\tilde{Q}}_n^2
| \psi_k \rangle
}{
\langle \psi_k |
\frac{\Omega_k}{2}
(\hat{\tilde{Q}}'_k)^2
| \psi_k \rangle
}
=
\frac{\omega_n}{\Omega_k}
\left(M^C_{nk}\right)^2.
\label{EPR:self}
\end{align}
Similarly, the cross-inductive and cross-capacitive EPRs are given by
\begin{align}
r^L_{k,mn}
&=
\frac{
\langle \psi_k |
-g^L_{mn}
\hat{\tilde{\Phi}}_m
\hat{\tilde{\Phi}}_n
| \psi_k \rangle
}{
\langle \psi_k |
\frac{\Omega_k}{2}
(\hat{\tilde{\Phi}}'_k)^2
| \psi_k \rangle
}
=
-\frac{
2g^L_{mn}M^L_{mk}M^L_{nk}
}{
\Omega_k
},
\nonumber\\
r^C_{k,mn}
&=
\frac{
\langle \psi_k |
g^C_{mn}
\hat{\tilde{Q}}_m
\hat{\tilde{Q}}_n
| \psi_k \rangle
}{
\langle \psi_k |
\frac{\Omega_k}{2}
(\hat{\tilde{Q}}'_k)^2
| \psi_k \rangle
}
=
\frac{
2g^C_{mn}M^C_{mk}M^C_{nk}
}{
\Omega_k
}.
\label{EPR:cross}
\end{align}
Here, $|\psi_k\rangle$ denotes a state with a nonzero excitation of normal mode $k$, such as a coherent state or a Fock state, and the transformation $\hat{\boldsymbol R}=\boldsymbol M\hat{\boldsymbol R}'$ has been used. The resulting expressions relate the EPRs directly to the elements of the symplectic transformation matrices.

Substituting Eq.~\eqref{EPR:self} into Eq.~\eqref{result:bare} yields the bare-mode frequencies:
$\omega_n = \sqrt{\sum_k r^L_{k,n}\Omega_k^2} =\sqrt{\sum_k r^C_{k,n}\Omega_k^2}$.
The elements of the symplectic transformation matrices can likewise be reconstructed from the self EPRs:
\begin{align}
M^L_{nk}
=
s^L_{k,n}
\sqrt{\frac{\Omega_k}{\omega_n}r^L_{k,n}}, \quad
M^C_{nk}
=
s^C_{k,n}
\sqrt{\frac{\Omega_k}{\omega_n}r^C_{k,n}},
\label{eq:M}
\end{align}
where $s^L_{k,n},s^C_{k,n}\in\{+1,-1\}$ encode the signs of the corresponding transformation-matrix elements. The procedure for determining these signs and extracting the EPRs from $\boldsymbol Y(\omega)$ is described in Sec.~\ref{section:EPRs_Y}.

Substituting Eq.~\eqref{eq:M} into Eq.~\eqref{result:bare} expresses the bare-mode frequencies and coupling strengths in terms of the normal-mode frequencies and self EPRs, as summarized in Eq.~\eqref{eq:bare} of Sec.~\ref{sec:Y-EPR}. We refer to this reconstruction scheme as the \textit{self-EPR method}. Alternatively, the coupling strengths can be reconstructed from the cross EPRs by combining Eqs.~\eqref{EPR:cross} and \eqref{eq:M}, defining the \textit{cross-EPR method}:
\begin{align}
g^L_{mn}
= -\frac{\sqrt{\omega_m\omega_n}}{2}
\left\langle
\frac{s^L_{k,m}s^L_{k,n}r^L_{k,mn}}
{\sqrt{r^L_{k,m}r^L_{k,n}}}
\right\rangle_k, \quad
g^C_{mn}
= \frac{\sqrt{\omega_m\omega_n}}{2}
\left\langle
\frac{s^C_{k,m}s^C_{k,n}r^C_{k,mn}}
{\sqrt{r^C_{k,m}r^C_{k,n}}}
\right\rangle_k.
\end{align}
Here, $\langle\cdot\rangle_k$ denotes averaging over the retained normal modes for which the corresponding expressions are well defined. In the ideal limit of frequency-independent capacitance and inductance matrices, both reconstruction methods are equivalent, and the coupling coefficients obtained from individual normal modes are identical. In realistic electromagnetic structures, however, the frequency dependence of the effective circuit matrices, as discussed in Sec.~\ref{section:EPRs_Y}, generally leads to mode-dependent coupling estimates. Modal averaging mitigates this dependence, yielding a single effective coupling coefficient for each interaction channel. Both methods provide the capacitive and inductive coupling strengths required to evaluate the excitation-conserving and counter-rotating interactions, $g^\Delta_{mn}$ and $g^\Sigma_{mn}$. The validity of both reconstruction methods is demonstrated through the numerical benchmarks presented in Appendix~\ref{sec:verification}.

\subsection{Modal analysis and energy participation extraction from admittance matrix}
\label{section:EPRs_Y}

In the Y-EPR framework, all EPRs and the sign matrix are extracted from the frequency-dependent multiport admittance matrix $\mathbf{Y}(\omega)$ of the device layout, instead of using eigenmode electromagnetic simulations, as in conventional EPR approaches\cite{minev2021energy,yu2024using}. This formulation offers three principal advantages. First, it provides a unified means of evaluating the inductive and capacitive energy participations of individual circuit elements, as well as the inductive and capacitive coupling energies between distinct elements, at each normal-mode frequency. Second, the use of driven-port simulations facilitates the identification of individual elements and their associated modal responses, avoiding the mode-assignment ambiguities that can arise in eigenmode simulations of large and electromagnetically complex layouts. Third, driven-port simulations are naturally amenable to parallelization, offering a practical advantage for large-scale systems with increasing numbers of qubits and circuit elements.

To reconstruct the bare-mode parameters from the admittance matrix $\mathbf{Y}(\omega)$, we first identify the normal-mode frequencies $\Omega_k$ and the corresponding voltage vectors $\mathbf{V}_k$. 
At each resonance, we extract the local inverse-inductance and capacitance matrices, $\mathbf{L}^{-1}(\Omega_k)$ and $\mathbf{C}(\Omega_k)$, respectively, and compute the capacitive current vector $\mathbf{I}_k$.
These quantities are then used to evaluate the EPRs and determine the signs of the modal amplitudes.

The frequency-dependent multiport admittance matrix $\mathbf{Y}(\omega)$ relates the port-current vector $\mathbf{I}(\omega)$ to the port-voltage vector $\mathbf{V}(\omega)$ through $\mathbf{I}(\omega)=\mathbf{Y}(\omega)\mathbf{V}(\omega)$. In the absence of external excitation, the normal modes satisfy $\mathbf{Y}(\Omega_k)\mathbf{V}(\Omega_k)=\mathbf{0}$, where $\Omega_k$ denotes the frequency of the $k$-th normal mode. A nontrivial solution exists when $\mathbf{Y}(\Omega_k)$ is singular, yielding the characteristic equation
$\det\left[\mathbf{Y}(\Omega_k)\right]=0$. 
Once $\Omega_k$ is determined, the corresponding mode vector $\mathbf{V}(\Omega_k)$ is obtained by solving
\begin{align}
\mathbf{Y}(\Omega_k)\mathbf{V}(\Omega_k)=\mathbf{0}.
\label{eq:eigen}
\end{align}
To separate the inductive and capacitive contributions, we adopt a local lumped-element approximation in the vicinity of each normal-mode frequency $\Omega_k$, within which the effective inductance matrix $\mathbf{L}$ and capacitance matrix $\mathbf{C}$ are treated as frequency independent. The admittance matrix is then expressed as $\mathbf{Y}(\omega)=\mathbf{L}^{-1}/(\rm j\omega)+\rm j\omega\mathbf{C}$. Combining this expression with its frequency derivative, $\mathbf{Y}'(\omega)=\partial\mathbf{Y}(\omega)/\partial\omega$, yields
\begin{align}
\mathbf{L}^{-1}(\Omega_k)
&=
\frac{\operatorname{Im}\!\left[
    \omega^2 \mathbf{Y}'(\omega) - \omega \mathbf{Y}(\omega)
\right]}{2}
\Biggr|_{\omega=\Omega_k},
\label{eq:yepr_inductance_from_y}\\
\mathbf{C}(\Omega_k)
&=
\frac{\operatorname{Im}\!\left[
    \omega \mathbf{Y}'(\omega) + \mathbf{Y}(\omega)
\right]}{2\omega}
\Biggr|_{\omega=\Omega_k}.
\label{eq:yepr_capacitance_from_y}
\end{align}
These expressions reconstruct the effective capacitance and inverse-inductance matrices directly from the local admittance response at each normal-mode frequency. The reconstruction is exact for frequency-independent lumped-element networks and provides a local effective description for systems exhibiting more general frequency-dependent electromagnetic responses.

Let $\mathbf{V}_k=\mathbf{V}(\Omega_k)$ be the peak voltage phasor
of the $k$-th normal mode obtained from Eq.~\eqref{eq:eigen}. In the local LC model
of Eqs.~\eqref{eq:yepr_inductance_from_y} and \eqref{eq:yepr_capacitance_from_y}, the corresponding capacitive current phasor is
$\mathbf{I}_k=\rm j\Omega_k\mathbf{C}(\Omega_k)\mathbf{V}_k$.
With the $e^{\rm j\omega t}$ convention, the time derivatives of node flux and charge
 give the voltage and capacitive current, respectively. Thus,
 $\mathbf{\Phi}_k={\mathbf{V}_k}/{(j\Omega_k)}$ and
$\mathbf{Q}_k={\mathbf{I}_k}/{(j\Omega_k)}$.
To match the bare-mode Hamiltonian, namely Eq.~\eqref{eq:H_bare}, we decompose the inductive and
capacitive energies in its canonical flux and charge
coordinates, using $\mathbf{L}^{-1}$ and $\mathbf{C}^{-1}$,
respectively. Substituting the phasor relations gives the cycle-averaged
energies in terms of the modal voltage and current  
$U_k^L=\frac{1}{4}\mathbf{\Phi}_k^\dagger
\mathbf{L}^{-1}(\Omega_k)\mathbf{\Phi}_k
=\frac{1}{4\Omega_k^2}\mathbf{V}_k^\dagger
\mathbf{L}^{-1}(\Omega_k)\mathbf{V}_k$, and
$U_k^C=\frac{1}{4}\mathbf{Q}_k^\dagger
\mathbf{C}^{-1}(\Omega_k)\mathbf{Q}_k
=\frac{1}{4\Omega_k^2}\mathbf{I}_k^\dagger
\mathbf{C}^{-1}(\Omega_k)\mathbf{I}_k$.
Here, $\dagger$ denotes the Hermitian conjugate. For peak-amplitude
phasors, the factor $1/4$ combines the factor $1/2$ in the quadratic
energy with the factor $1/2$ from cycle averaging. The contributions for an ordered index pair $(m,n)$ are
$U_{k,mn}^L=\frac{V_{km}^*[\mathbf{L}^{-1}(\Omega_k)]_{mn}V_{kn}}{4\Omega_k^2}$ and 
$U_{k,mn}^C=\frac{I_{km}^*[\mathbf{C}^{-1}(\Omega_k)]_{mn}I_{kn}}{4\Omega_k^2}$.
The diagonal terms give the self contributions. For $m\ne n$, the
$(m,n)$ and $(n,m)$ terms together give the energy contribution of
the unordered pair. Substituting these contributions into Eq.~\eqref{EPR}
gives the self EPRs
\begin{align}
\label{selfEPR:Y}
r_{k,n}^{L}
=\frac{V_{kn}^*[\mathbf{L}^{-1}(\Omega_k)]_{nn}V_{kn}}
{\mathbf{V}_k^\dagger\mathbf{L}^{-1}(\Omega_k)\mathbf{V}_k},
\qquad
r_{k,n}^{C}
&=\frac{I_{kn}^*[\mathbf{C}^{-1}(\Omega_k)]_{nn}I_{kn}}
{\mathbf{I}_k^\dagger\mathbf{C}^{-1}(\Omega_k)\mathbf{I}_k},
\end{align}
and the ordered cross EPRs
\begin{align}
r_{k,mn}^{L}
=\frac{V_{km}^*[\mathbf{L}^{-1}(\Omega_k)]_{mn}V_{kn}}
{\mathbf{V}_k^\dagger\mathbf{L}^{-1}(\Omega_k)\mathbf{V}_k},
\qquad
r_{k,mn}^{C}
&=\frac{I_{km}^*[\mathbf{C}^{-1}(\Omega_k)]_{mn}I_{kn}}
{\mathbf{I}_k^\dagger\mathbf{C}^{-1}(\Omega_k)\mathbf{I}_k}.
\end{align}

Finally, we determine the sign factors $s^L_{k,n}$ and $s^C_{k,n}$ entering the symplectic transformation in Eq.~\eqref{eq:M}. While the self EPRs in Eq.~\eqref{EPR:self} determine the magnitudes of the transformation-matrix elements, their signs are encoded in the relative modal amplitudes of the flux and charge coordinates, which are accessible through the modal voltage vector $\mathbf{V}_k$ and capacitive current vector $\mathbf{I}_k$, respectively.
For a reciprocal, lossless circuit, $\mathbf{V}_k$ can be chosen real up to an arbitrary overall phase. We fix this phase by requiring its component of largest magnitude to be real and positive and denote the resulting voltage vector by $\overline{\mathbf{V}}_k$. The corresponding capacitive current vector is given by $\overline{\mathbf{I}}_k=\rm j\Omega_k\mathbf{C}(\Omega_k)\overline{\mathbf{V}}_k$. Under the $e^{\rm j\omega t}$ convention, the sign factors are obtained as
\begin{align}
s^L_{k,n}=\operatorname{sgn}(\overline{V}_{kn}),
\qquad
s^C_{k,n}=\operatorname{sgn}(\overline{I}_{kn}/\rm j).
\end{align}
where $\operatorname{sgn}(x)$ returns $+1$ or $-1$ for positive or negative $x$, respectively. 

\subsection{Incorporation of Josephson nonlinearities}
\label{section:nonlinear}

Having established the symplectic transformation between the bare-mode and normal-mode representations in Sec.~\ref{sec:linear_derivation}, we now extend the Y-EPR framework to incorporate Josephson nonlinearities. The central observation is that the same transformation used to reconstruct the linear Hamiltonian also determines the zero-point phase fluctuations across Josephson junctions. These fluctuations provide a direct connection between the admittance-derived electromagnetic response and the nonlinear quantum Hamiltonian, enabling the reconstruction of nonlinear spectral properties from the same electromagnetic characterization.

For a superconducting circuit containing Josephson junctions indexed by $i$, the nonlinear contributions originate from the Josephson potentials expanded about their classical equilibrium phases $\bar{\varphi}_i$. Defining $\hat{\varphi}_i$ as the quantum phase fluctuation across junction $i$ relative to equilibrium, the nonlinear Hamiltonian is obtained by subtracting the constant, linear, and quadratic contributions:
\begin{equation}
\hat{H}^{\mathrm{nl}}
=
-\sum_i E_{Ji}
\left[
\cos\left(\bar{\varphi}_i+\hat{\varphi}_i\right)
-\cos\bar{\varphi}_i
+\sin\bar{\varphi}_i\,\hat{\varphi}_i
+\frac{\cos\bar{\varphi}_i}{2}\hat{\varphi}_i^2
\right],
\end{equation}
where $E_{Ji}$ is the corresponding Josephson energy. Notably, the linear terms  cancel by virtue of the equilibrium conditions of the full circuit, whereas the quadratic terms are already incorporated into the linearized Hamiltonian through the effective Josephson inductances.
Consequently, $\hat{H}^{\mathrm{nl}}$ contains only terms of third order and higher in the junction phase fluctuations.

The junction phase fluctuations can be expressed in terms of the independent bare-mode flux coordinates as
$\hat{\varphi}_i
=\varphi_0^{-1}
\sum_m
\eta_{im}\hat{\Phi}_m$,
where $\eta_{im}$ specifies the relation between junction $i$ and bare-mode flux coordinate $m$, as introduced in the linear regime. For a junction whose differential flux is directly represented by bare mode $n$, $\eta_{im}=\delta_{mn}$. For a junction connecting two bare-mode coordinates $l$ and $n$, $\eta_{im}=\delta_{ml}-\delta_{mn}$, provided that the corresponding coordinates directly represent the fluxes at the junction terminals.

Applying the symplectic transformation derived in Sec.~\ref{sec:linear_derivation}, i.e.,
$\hat{\boldsymbol{\Phi}}=
\boldsymbol{Z}^{1/2}
\boldsymbol{M}^{L}
\hat{\tilde{\boldsymbol{\Phi}}}'$,
together with the canonical quantization
$\hat{\tilde{\Phi}}'_k
={(\hat a_k+\hat a_k^\dagger)}/{\sqrt{2}}$,
the junction phase fluctuations can be expressed in the normal-mode basis as
$\hat{\varphi}_i=
\sum_k
\lambda_{ik}
\left(
\hat a_k+\hat a_k^\dagger
\right)$,
where $\lambda_{ik}$ denotes the dimensionless zero-point phase fluctuation across junction $i$ associated with normal mode $k$. Combining the symplectic transformation with the junction-flux relation yields
$\lambda_{ik}=
\varphi_0^{-1}
\sum_m
\eta_{im}
\sqrt{Z_m/2}\,
M^L_{mk}$,
where $Z_m$ is the characteristic impedance of bare mode $m$, and $M^L_{mk}$ describes its contribution to normal mode $k$.
Substituting the transformation coefficients obtained from the inductive energy participation ratios, i.e., Eq.~\eqref{eq:M}, gives
$\lambda_{ik}
=\varphi_0^{-1}
\sum_m
\eta_{im}s^L_{k,m}
\sqrt{
{Z_m\Omega_k r^L_{k,m}}
/{(2\omega_m)}
}$.
For bare-mode coordinates represented by individual effective Josephson inductances, using $Z_m=\omega_m L_{Jm}$ and $L_{Jm}=\varphi_0^2/(E_{Jm}\cos\bar{\varphi}_m)$, this expression reduces to
\begin{equation}
\lambda_{ik}
=
\frac{1}{\sqrt{2}}
\sum_m
\eta_{im}s^L_{k,m}
\sqrt{
\frac{\Omega_k r^L_{k,m}}
{E_{Jm}\cos\bar{\varphi}_m}
}.
\end{equation}
This relation directly connects the junction zero-point phase fluctuations to the admittance-derived inductive energy participation ratios and equilibrium Josephson parameters. The general symplectic expression remains applicable to junctions involving multiple bare-mode coordinates, while the simplified participation-ratio expression requires the corresponding effective inductance representation. Thus, the junction phase fluctuations needed to construct the nonlinear Hamiltonian are determined by the same electromagnetic information used in the linear analysis.

Once the junction phase fluctuations are reconstructed, the nonlinear Hamiltonian follows by substituting their normal-mode expansions into the Josephson potentials. The resulting Hamiltonian takes the form
\begin{equation}
\hat H_{\rm normal}
=
\sum_k
\Omega_k
\hat a_k^\dagger\hat a_k
+
\hat H^{\mathrm{nl}},
\end{equation}
where $\Omega_k$ denotes the linearized normal-mode frequency. The resulting multimode Hamiltonian can then be numerically diagonalized in a truncated Fock basis to obtain the nonlinear-corrected energy spectrum. This procedure incorporates contributions from all orders of the retained Josephson potential, including nonlinear interactions that may not be adequately captured by a low-order perturbative treatment. Numerical accuracy is controlled by convergence with respect to the retained normal modes and the Hilbert-space truncation.

The calculated eigenenergies provide a direct route to extracting the nonlinear spectral parameters. Let $E_{\boldsymbol n}$ denote the eigenenergy of the dressed state adiabatically connected to the normal-mode Fock state $|\boldsymbol n\rangle$, where $\boldsymbol n=(n_1,n_2,\ldots)$ specifies the occupation numbers of the normal modes. The nonlinear-corrected transition frequency, self-Kerr coefficient, and cross-Kerr coefficient are then defined as
\begin{align}
\widetilde{\Omega}_k
&=
E_{\boldsymbol e_k}
-
E_{\boldsymbol 0},
\nonumber\\
\alpha_k
&=
E_{2\boldsymbol e_k}
-
2E_{\boldsymbol e_k}
+
E_{\boldsymbol 0},
\nonumber\\
\chi_{kl}
&=
E_{\boldsymbol e_k+\boldsymbol e_l}
-
E_{\boldsymbol e_k}
-
E_{\boldsymbol e_l}
+
E_{\boldsymbol 0},
\qquad k\neq l.
\label{eq:nonlinear_spectral_parameters}
\end{align}
Here, $\boldsymbol 0$ denotes the normal-mode vacuum, while $\boldsymbol e_k$ represents a single excitation in mode $k$. These spectral definitions do not require a weak-nonlinearity approximation and remain applicable when higher-order Josephson contributions are significant, provided that the corresponding dressed states can be consistently identified.

When the relevant low-energy spectrum admits an occupation-diagonal description and higher-order occupation-dependent interactions are negligible within the energy range of interest, the extracted parameters define an effective Kerr Hamiltonian,
\begin{equation}
\hat  H^{\rm eff}_{\rm normal}
=
\sum_k
\widetilde{\Omega}_k
\hat a_k^\dagger\hat a_k
+
\sum_k
\frac{\alpha_k}{2}
\hat a_k^{\dagger 2}\hat a_k^2
+
\sum_{k<l}
\chi_{kl}
\hat a_k^\dagger\hat a_k
\hat a_l^\dagger\hat a_l.
\end{equation}
Here, $\widetilde{\Omega}_k$, $\alpha_k$, and $\chi_{kl}$ characterize the nonlinear-corrected normal-mode frequencies and the leading occupation-dependent interactions. Although these parameters are extracted directly from the numerically calculated spectrum, the effective Kerr Hamiltonian represents a reduced description of the full nonlinear system. Its accuracy depends on the significance of higher-order interactions and resonant mode-conversion processes, which may require an explicit treatment beyond the occupation-diagonal approximation.

For circuits in which the leading nonlinear corrections are dominated by the quartic Josephson terms, the self-Kerr and cross-Kerr coefficients admit simple analytical expressions. Expanding the Josephson potential to fourth order and retaining the quartic contribution gives
\begin{equation}
\hat H_{\mathrm{nl}}^{(4)}
=
-\sum_i
\frac{E_{Ji}\cos\bar{\varphi}_i}{24}
\left[
\sum_k
\lambda_{ik}
\left(
\hat a_k+\hat a_k^\dagger
\right)
\right]^4.
\end{equation}
Normal ordering this expression and retaining the secular terms yields the leading-order self-Kerr and cross-Kerr coefficients,
\begin{align}
\alpha_k^{(4)}
&=
-\frac{1}{2}
\sum_i
E_{Ji}\cos\bar{\varphi}_i\,
\lambda_{ik}^4,
\nonumber\\
\chi_{kl}^{(4)}
&=
-\sum_i
E_{Ji}\cos\bar{\varphi}_i\,
\lambda_{ik}^2\lambda_{il}^2,
\qquad k\neq l.
\end{align}
These expressions recover the conventional quartic Kerr approximation discussed in Refs.~\citenum{minev2021circuit, yu2024using}, and provide an analytical connection between the Josephson parameters, the normal-mode phase fluctuations, and the resulting nonlinear interactions. Their applicability requires that contributions from other nonlinear orders be negligible at the desired accuracy. Such contributions are naturally incorporated in the general numerical treatment of the full Josephson Hamiltonian described above.

The hybrid-coupled qubit--resonator system in Sec.~\ref{sec:QR} provides a representative example in which the leading quartic approximation can be used to characterize the cross-Kerr interaction. In contrast, the flux-biased double-transmon coupler considered in Sec.~\ref{sec:DTC} illustrates a more general nonlinear regime, where the equilibrium Josephson phases and multimode interactions can make higher-order contributions important. In such cases, numerical diagonalization of the reconstructed nonlinear Hamiltonian provides a systematic route to determining the dressed spectrum and the associated nonlinear parameters without relying on the quartic approximation.

In summary, Y-EPR establishes a direct connection between the admittance-derived symplectic transformation and the nonlinear Hamiltonian of superconducting quantum circuits. By reconstructing the junction zero-point phase fluctuations from the linear electromagnetic response, the framework enables the construction and numerical diagonalization of the full Josephson Hamiltonian, together with the extraction of nonlinear spectral parameters. The conventional quartic Kerr expressions emerge as an analytical approximation in the appropriate regime. Combined with the bare-mode Hamiltonian reconstruction developed in Sec.~\ref{sec:linear_derivation}, this provides complementary linear and nonlinear descriptions derived from a common electromagnetic characterization, forming the theoretical foundation of the integrated layout-to-Hamiltonian workflow presented in Sec.~\ref{sec:workflow}.

\subsection{Workflow for bare- and normal-mode Hamiltonian reconstruction using Y-EPR}
\label{sec:workflow}

\begin{figure*}[htbp]
    \centering
\includegraphics[width=1\textwidth]{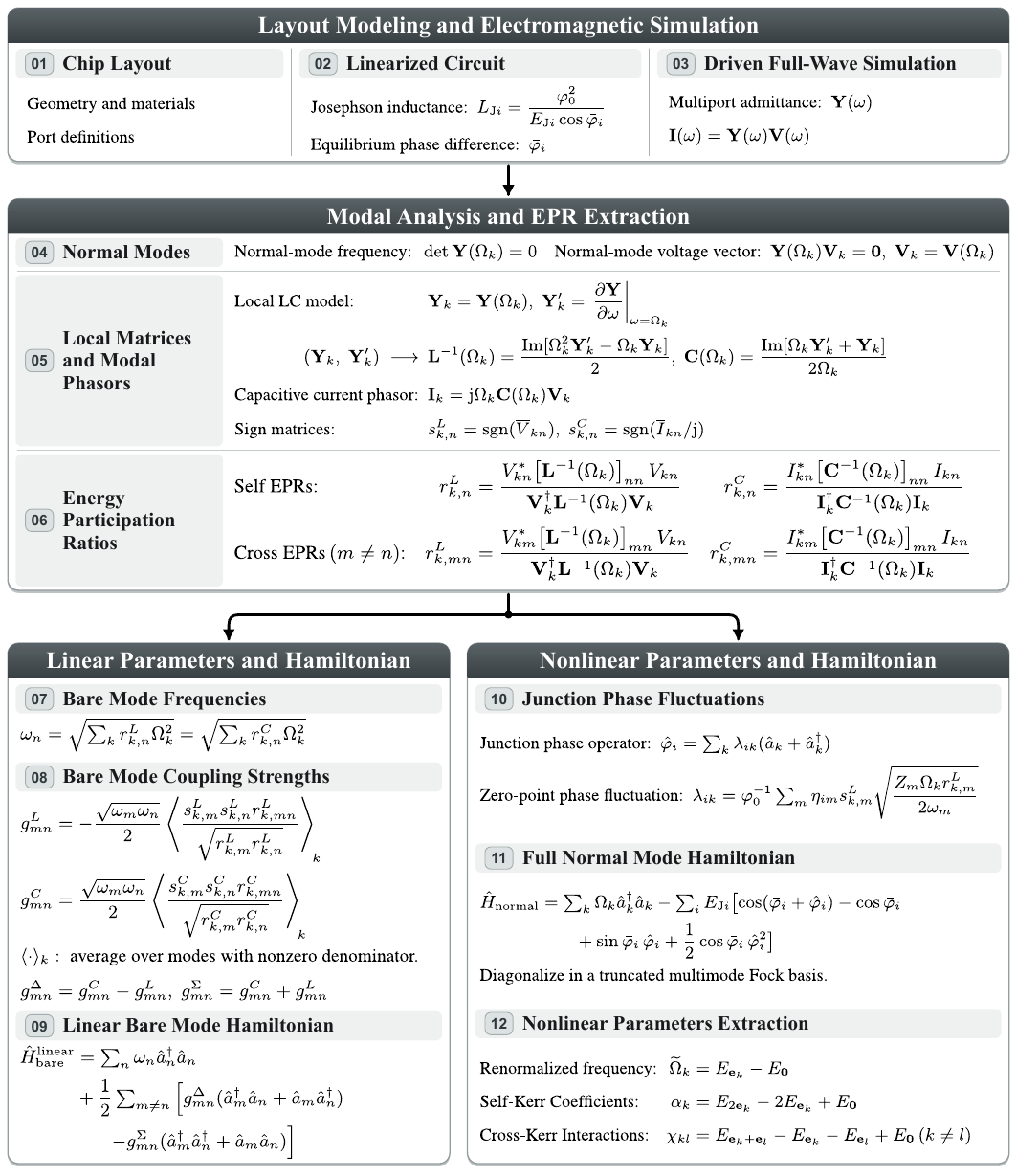}
    \caption{\textbf{Y-EPR workflow for layout-to-Hamiltonian reconstruction.} Stage I (steps 01--03) translates the physical device layout into a frequency-dependent multiport admittance matrix $\mathbf{Y}(\omega)$ through driven-modal full-wave electromagnetic simulations of the linearized circuit. Stage II (steps 04--06) characterizes the collective electromagnetic modes and resolves their capacitive and inductive energy participations, including the corresponding modal sign factors. These quantities provide the common input for two complementary reconstruction branches. Stage III (steps 07--09) establishes the linear bare-mode Hamiltonian, explicitly resolving the capacitive and inductive coupling channels and their contributions to excitation-conserving and counter-rotating interactions. Stage IV (steps 10--12) incorporates Josephson nonlinearities through junction zero-point phase fluctuations and extracts dressed transition frequencies, self-Kerr coefficients, and cross-Kerr interactions from the numerically calculated energy spectrum.}
    \label{fig:workflow}
\end{figure*}

The preceding sections establish the theoretical foundations of bare- and normal-mode Hamiltonian reconstruction using Y-EPR. Here, we consolidate these developments into a systematic layout-to-Hamiltonian workflow, as illustrated in Fig.~\ref{fig:workflow}. The workflow comprises four stages, progressing from electromagnetic simulation and modal analysis to the reconstruction of linear bare-mode and nonlinear normal-mode Hamiltonians.

\textit{Stage I: Layout modeling and electromagnetic simulation (steps 01–03)}. The workflow begins with the physical device geometry, material properties, and lumped ports assigned to the selected circuit degrees of freedom. Josephson junctions are linearized about their classical equilibrium phases, and the corresponding effective inductances are incorporated into the electromagnetic model. Driven-port full-wave simulations are then performed to obtain the frequency-dependent multiport admittance matrix $Y(\omega)$. For parameter sweeps involving only changes in the linearized Josephson inductances, the admittance response can be updated from a reference electromagnetic simulation by modifying the junction contributions, avoiding repeated full-wave simulations at each operating point.

\textit{Stage II: Modal analysis and energy participation ratio extraction (steps 04–06)}. The extracted admittance matrix is analyzed to determine the normal-mode frequencies $\Omega_k$ and their associated voltage and current eigenvectors. The frequency dependence of $Y(\omega)$ at each normal mode frequency provides the effective capacitive and inductive response matrices, from which the self- and cross-energy participation ratios are evaluated. Together with the relative signs of the modal amplitudes, these quantities provide the inputs required for reconstructing the quantum Hamiltonians.

\textit{Stage III: Linear bare-mode Hamiltonian reconstruction (steps 07–09)}. The normal-mode frequencies, energy participation ratios, and sign matrices are used to construct the symplectic transformation connecting the normal-mode and bare-mode representations. This transformation determines the bare-mode frequencies $\omega_n$ and separately reconstructs the capacitive and inductive coupling strengths, $g_{mn}^{C}$ and $g_{mn}^{L}$. Their difference and sum yield the excitation-conserving and counter-rotating coupling coefficients, $g_{mn}^{\Delta}$ and $g_{mn}^{\Sigma}$, respectively. The resulting bare-mode Hamiltonian explicitly resolves the interaction channels between the selected circuit degrees of freedom.

\textit{Stage IV: Nonlinear normal-mode Hamiltonian reconstruction (steps 10–12)}. In parallel with \textit{Stage III}, the same modal information is used to determine the zero-point phase fluctuations across the Josephson junctions. These fluctuations provide the basis for expressing the Josephson nonlinearities in the normal-mode representation. The resulting nonlinear Hamiltonian can be treated perturbatively, or numerically diagonalized within a truncated multimode Fock basis to obtain the nonlinear-corrected energy spectrum. The corresponding transition frequencies and self- and cross-Kerr coefficients are then extracted from the calculated eigenenergies.

Together, \textit{Stages III} and \textit{IV} provide complementary Hamiltonian descriptions derived from a common electromagnetic response $Y(\omega)$: the bare-mode representation resolves the underlying capacitive and inductive coupling mechanisms, whereas the normal-mode representation characterizes the nonlinear spectral properties. By establishing a systematic and physically interpretable connection between device layouts and quantum Hamiltonians, this workflow provides a computational foundation for quantum electronic design automation (Q-EDA). In particular, emerging AI-agent technologies offer opportunities to integrate automated layout generation, electromagnetic simulation, Hamiltonian reconstruction, and performance evaluation into iterative design and optimization loops. Within such frameworks, Y-EPR could serve as a physics-based modeling component, providing quantitative Hamiltonian parameters and interaction-level insights to guide automated design decisions toward scalable superconducting quantum processors.

\backmatter

\bmhead{Acknowledgements}
This research was supported by the Guangdong Provincial Quantum Science Strategic Initiative (Grant No. GDZX2407001).

\bmhead{Author contributions}
L. J. conceived the research and supervised the project. K. Y. and L. J. developed the Y-EPR framework and established its theoretical foundations. Q. G. and K. Y. performed the electromagnetic simulations and analyzed the results. All authors contributed to the interpretation of the results, preparation and revision of the manuscript, and approved its final version.

\clearpage

\begin{appendices}

\section{Electromagnetic Modeling, Admittance Extraction, and Mode-Field Reconstruction}
\label{sec:EMsetup}
\setcounter{equation}{0}
\setcounter{figure}{0}
\setcounter{table}{0}

This appendix describes the electromagnetic modeling and multiport admittance extraction for the three superconducting circuit architectures studied in this work. We first present the full-wave simulation setup and frequency-dependent admittance extraction, followed by the device-specific layouts and port configurations. Finally, we describe the reconstruction of normal-mode electromagnetic fields from the extracted modal voltage distributions.

\subsection{Full-Wave Electromagnetic Modeling and Admittance Extraction}
The multiport admittance matrix $\mathbf{Y}(\omega)$ is obtained from driven-modal full-wave electromagnetic simulations of the superconducting device layouts. Josephson junctions are represented by lumped inductances derived from the local curvature of their potentials at the classical equilibrium configuration, as detailed in Appendix~\ref{sec:DTC_app}. Lumped ports are assigned to the selected circuit branches to characterize their voltage--current response. For junction branches included in the port representation, the corresponding inductances are connected in parallel with the ports.
All electromagnetic simulations employ silicon substrates with a relative permittivity of $\varepsilon_r=11.7$. The superconducting metal surfaces are approximated as perfect electric conductors. Adaptive mesh refinement is continued until the maximum change in the scattering parameters between successive passes satisfies $\Delta S\leq 0.001$. The substrate dimensions and Josephson-junction parameters used for the three device architectures are summarized in Table~\ref{tab:em_simulation_parameters}.
The frequency-dependent admittance matrix is sampled using a two-stage procedure. An initial frequency sweep over $\omega/(2\pi)=0.1$--$10\,\mathrm{GHz}$ provides a broad characterization of the electromagnetic response and identifies candidate resonances. These candidates are subsequently refined through local frequency sweeps with a frequency increment of $5\,\mathrm{kHz}$ in $\omega/(2\pi)$. In the lossless approximation, the normal-mode frequencies $\Omega_k$ are determined from $\det[\mathbf{Y}(\Omega_k)]=0$, numerically identified by the minima of the smallest singular value of $\mathbf{Y}(\omega)$. The corresponding null vectors $\mathbf{V}_k$ and the frequency derivatives $\left.\partial\mathbf{Y}/\partial\omega\right|_{\omega=\Omega_k}$ are then evaluated for the modal and energy-participation analysis described in Sec.~\ref{section:EPRs_Y}.

\begin{table}[htbp]
    \centering
    \caption{Substrate dimensions and Josephson-junction parameters used in the electromagnetic models of the qubit--resonator system (QR), double-transmon coupler (DTC) architecture, and $3\times3$ two-dimensional qubit grid. The DTC junction parameters are specified in Table~\ref{tab:DTC_parameters}.}
    \label{tab:em_simulation_parameters}
    \begin{tabular}{llll}
        \hline
        Parameter & QR & DTC & $3\times3$ grid \\
        \hline
        Substrate dimensions ($\mathrm{mm}$)
        & $0.8\times0.85\times0.5$
        & $5\times3\times0.4$
        & $10\times10\times0.4$ \\
        Qubit junction inductance (nH)
        & $7.5817028$
        & Table~\ref{tab:DTC_parameters}
        & DTC-based \\
        Coupling junction inductance (nH)
        & $20$--$50$
        & Table~\ref{tab:DTC_parameters}
        & DTC-based \\
        \hline
    \end{tabular}
\end{table}

\subsection{Device-Specific Modeling and Port Configurations}

\textit{Qubit--resonator system.} Fig.~\ref{fig:QR}(a) shows the layout of the hybrid-coupled qubit--resonator system studied in Sec.~\ref{sec:QR}. The transmon qubit is coupled to a coplanar-waveguide resonator through both capacitive and Josephson-mediated inductive interactions. Two lumped ports are defined: \texttt{Port\_Q}, connecting the transmon island to ground in parallel with the qubit junction inductance $L_{J_q}$, and \texttt{Port\_R}, spanning the gap between the resonator center conductor and ground. The coupling Josephson junction is represented by an inductance $L_{J_c}$ connecting the qubit and resonator.
The resulting two-port admittance matrix is expressed in the port order $(q,r)$. 

\textit{Double-transmon coupler architecture.}
The DTC architecture studied in Sec.~\ref{sec:DTC} comprises two grounded qubits, $\mathrm{q}_1$ and $\mathrm{q}_2$, coupled through two intermediate transmons, $\mathrm{c}_3$ and $\mathrm{c}_4$, as shown in Fig.~\ref{fig:DTC}(a). Each of the four nodes is connected to ground through a Josephson junction, while an additional junction connects $\mathrm{c}_3$ and $\mathrm{c}_4$, forming a flux-tunable superconducting loop.
Four lumped ports are assigned to the node-to-ground junction branches, yielding a $4\times4$ admittance matrix in the order $(\mathrm{q}_1,\mathrm{q}_2,\mathrm{c}_3,\mathrm{c}_4)$. For comparison with black-box quantization (BBQ) approach, a separate five-port representation is employed, with the additional port placed across the shared junction between $\mathrm{c}_3$ and $\mathrm{c}_4$.
To investigate the influence of inter-node capacitance, an additional shunt capacitance $C^{\mathrm{add}}_{\mathrm{c}_3\mathrm{c}_4}=2$, $15$, $28.9\,\mathrm{fF}$ is introduced in parallel with the shared junction. A separate zero-flux reference admittance is obtained for each capacitance configuration, using the Josephson-junction parameters listed in Table~\ref{tab:DTC_parameters}. The flux-dependent response is subsequently reconstructed by updating the inductive contributions of the three junctions forming the DTC loop, following Eq.~\eqref{eq:general_Y_reconstruction}. 

\textit{Two-dimensional qubit grid.}
The $3\times3$ grid layout considered in Sec.~\ref{sec:grid_app} extends the DTC-based coupling architecture to nine qubits arranged on a square lattice. Twelve DTCs connect the nearest-neighbor qubit pairs, while twelve open-ended half-couplers complete the perimeter geometry.
The electromagnetic characterization proceeds in two stages. First, representative four-port subsystems are examined to determine the exchange-cancellation conditions of two geometrically distinct link classes: the corner--edge connection $\mathrm{q}_1$--$\mathrm{q}_8$ and the edge--center connection $\mathrm{q}_2$--$\mathrm{q}_9$. These calculations retain the four ports associated with the corresponding qubit--DTC--qubit subsystem, following the port configuration used in Sec.~\ref{sec:DTC}. Second, the complete grid is characterized using 33 lumped ports, one for each of the 9  qubits and each of the 24 transmon nodes forming the twelve DTCs. The electromagnetic model retains the entire qubit--coupler network, including the flux-dependent Josephson inductances of all constituent junctions. The resulting frequency-dependent $33\times33$ admittance matrix serves as a common electromagnetic representation for characterizing selected subsystems. Through the multiport admittance reduction described in Appendix~\ref{sec:admittance_reduction}, an effective $n\times n$ ($n<33$) admittance matrix can be obtained for any subset of ports while preserving the linear electromagnetic influence of the eliminated degrees of freedom. As a representative case, Sec.~\ref{sec:grid_app} considers the reduced nine-qubit system ($n=9$), in which all nine qubit ports are retained and the coupler-mediated interactions are incorporated into the reduced admittance matrix.

\subsection{Reconstruction of Normal-Mode Electromagnetic Fields}
\label{app:dtc-fields}

To visualize the flux-dependent electromagnetic field distributions in Fig.~\ref{fig:DTC}(e), we coherently excite the four ports using the relative amplitudes and phases of the normal-mode voltage vector $\mathbf{V}_k$. We use the power-wave convention for ports with real reference impedances\cite{kurokawa1965power}. With total incident power $P_{\mathrm{tot}}$, we set the incident power $P_p$ and relative phase $\theta_p$ at each port to
\begin{equation}
P_p=P_{\mathrm{tot}}
\frac{|V_{kp}|^2/R_p}{\sum_j |V_{kj}|^2/R_j},
\qquad
\theta_p=\arg\left(\frac{V_{kp}}{V_{k,\mathrm{ref}}}\right),
\label{eq:DTC_field_excitation}
\end{equation}
where $V_{kp}$ is the modal voltage at port $p$, $R_p$ is its reference impedance, and $V_{k,\mathrm{ref}}$ defines the phase reference.

For each flux bias, the three Josephson inductances of the DTC loop are updated accordingly, and the four ports are excited at the frequency $\Omega_d$ of the tracked coupler mode. We set $R_p=50\,\mathrm{k}\Omega$ for all ports, $P_{\mathrm{tot}}=1\,\mathrm{W}$, and use $\mathrm{c}_3$ as the phase reference. The corresponding excitation parameters are summarized in Table~\ref{tab:DTC_field_sources}. Both field distributions in Fig.~\ref{fig:DTC}(e) are displayed using the same logarithmic color scale.

\begin{table}[h]
\centering
\caption{Four-port excitations used to reconstruct the electromagnetic fields distribution shown in Fig.~\ref{fig:DTC}(e). Each port entry specifies the incident power $P_p$ (W) and relative phase $\theta_p$ (degrees).}
\label{tab:DTC_field_sources}
\setlength{\tabcolsep}{4pt}
\begin{tabular}{@{}cccccc@{}}
\hline
& & \multicolumn{4}{c}{Port excitation $(P_p,\theta_p)$} \\
\raisebox{0.5\normalbaselineskip}[0pt][0pt]{$\Phi_{\mathrm{ext}}/\Phi_0$}
& \raisebox{0.5\normalbaselineskip}[0pt][0pt]{$\Omega_d/2\pi$ (GHz)}
& $\mathrm{q}_1$ & $\mathrm{q}_2$
& $\mathrm{c}_3$ & $\mathrm{c}_4$ \\
\hline
$0$ & $6.174473$
& $(0.00488,0^\circ)$
& $(0.00742,180^\circ)$
& $(0.49306,0^\circ)$
& $(0.49465,180^\circ)$ \\
$0.3095$ & $5.206856$
& $(0.000295,0^\circ)$
& $(0.06367,0^\circ)$
& $(0.006034,0^\circ)$
& $(0.9300,0^\circ)$ \\
\hline
\end{tabular}
\end{table}

\section{Josephson inductance linearization and flux-dependent admittance reconstruction}
\label{sec:DTC_app}
\setcounter{equation}{0}
\setcounter{figure}{0}
\setcounter{table}{0}

This appendix establishes a procedure for reconstructing the flux-dependent admittance matrix $\mathbf{Y}(\omega)$ of Josephson circuits from a reference electromagnetic simulation. We first derive the effective Josephson inductances from the equilibrium potential and then incorporate their flux dependence into the admittance matrix. The procedure is illustrated using the double-transmon coupler (DTC) architecture studied in Sec.~\ref{sec:DTC}.

\subsection{Equilibrium phases and Josephson inductance linearization}
\label{sec:general_equilibrium}

Consider a superconducting circuit described by $n$ independent node phases $\boldsymbol{\varphi}=(\varphi_1,\ldots,\varphi_n)^{\mathsf T}$, with corresponding node fluxes related by $\boldsymbol{\Phi}=\varphi_0\boldsymbol{\varphi}$, where $\varphi_0=\Phi_0/(2\pi)$ is the reduced flux quantum. At a prescribed external flux, the classical equilibrium configuration $\bar{\boldsymbol{\varphi}}$ is determined by the stationary conditions of the total circuit potential $U$,
\begin{equation}
\left.
\frac{\partial U}{\partial\varphi_i}
\right|_{\boldsymbol{\varphi}=\bar{\boldsymbol{\varphi}}}
=0,
\qquad i=1,\ldots,n.
\end{equation}
These conditions express Kirchhoff's current balance at each independent node in the absence of externally injected dc currents. A local expansion about a stable equilibrium of a flux-biased Josephson circuit\cite{miano2023extrema} yields the quadratic inductive energy $U^{(2)}=\boldsymbol{\Phi}^{\mathsf T}\mathbf L^{-1}\boldsymbol{\Phi}/2$, where $\boldsymbol{\Phi}$ now denotes the node-flux fluctuations relative to the equilibrium configuration, consistent with the linearized Hamiltonian in Sec.~\ref{sec:linear_derivation}. Therefore, the inverse inductance matrix is determined by the Hessian of the potential,

\begin{equation}
[\mathbf L^{-1}]_{ij}
=
\frac{1}{\varphi_0^2}
\left.
\frac{\partial^2 U}
{\partial\varphi_i\,\partial\varphi_j}
\right|_{\boldsymbol{\varphi}=\bar{\boldsymbol{\varphi}}}.
\label{eq:general_matrix_inductance}
\end{equation}
For a Josephson junction with potential energy $-E_J\cos\delta$, where $\delta$ denotes the gauge-invariant phase difference across the junction, the corresponding  inverse inductance is solved as\cite{minev2021energy}
\begin{equation}
L_J^{-1}
=
\frac{E_J}{\varphi_0^2}
\cos\bar{\delta},
\label{eq:general_scalar_inductance}
\end{equation}
where $\bar{\delta}$ is evaluated at the circuit equilibrium. The inverse inductance may become negative when $\cos\bar{\delta}<0$, without necessarily destabilizing the circuit, since stability is governed by the positive definiteness of the total potential Hessian.
For the qubit--resonator circuit in Sec.~\ref{sec:QR}, both the qubit and coupling junctions have zero equilibrium phase differences, giving $L_J=\varphi_0^2/E_J$. In contrast, flux-tunable circuits such as SQUIDs (superconducting quantum interference device) and DTCs generally exhibit nonzero equilibrium phase differences, requiring their effective inductances to be evaluated at each flux bias.
\subsection{Admittance reconstruction from a reference bias}
\label{sec:general_reconstruction}
For a circuit containing $m$ Josephson junctions and $n$ independent node coordinates, let $\mathbf B$ denote the $m\times n$ branch--node incidence matrix, which maps node-phase fluctuations to junction-phase fluctuations. The junction contribution to the inverse inductance matrix in node coordinates is
\begin{equation}
\bigl(\mathbf L^{-1}\bigr)_{\!J}
=
\mathbf B^{\mathsf T}
\operatorname{diag}\!\left(
L_{J1}^{-1},\ldots,L_{Jm}^{-1}
\right)
\mathbf B.
\label{eq:junction_node_inductance}
\end{equation}
This expression incorporates both grounded junctions and junctions connecting distinct nodes, with the latter contributing off-diagonal inductive matrix elements.
Using the $e^{\rm j\omega t}$ phasor convention, the linearized Josephson junctions contribute $\bigl(\mathbf L^{-1}\bigr)_{\!J}/(\rm j\omega)$ to the nodal admittance matrix. Separating this contribution from the remaining electromagnetic environment\cite{nigg2012black}, the admittance at a reference flux bias can be written as
\begin{equation}
\mathbf Y_{\mathrm{ref}}(\omega)
=
\mathbf Y_{\mathrm{env}}(\omega)
+
\frac{
\bigl(\mathbf L^{-1}\bigr)_{\!J,\mathrm{ref}}
}{\rm j\omega},
\end{equation}
where $\mathbf Y_{\mathrm{env}}(\omega)$ contains the full frequency-dependent response of the electromagnetic environment at a reference flux, including all fixed capacitive and inductive contributions.
Assuming that the electromagnetic environment and junction capacitances remain unchanged with external flux, the admittance at an arbitrary operating point is reconstructed by replacing the reference Josephson inductive contribution with that evaluated at the target bias,
\begin{equation}
\mathbf Y(\omega,\Phi_{\mathrm{ext}})
=
\mathbf Y_{\mathrm{ref}}(\omega)
+
\frac{
\bigl(\mathbf L^{-1}\bigr)_{\!J}(\Phi_{\mathrm{ext}})
-
\bigl(\mathbf L^{-1}\bigr)_{\!J,\mathrm{ref}}
}{\rm j\omega}.
\label{eq:general_Y_reconstruction}
\end{equation}
The reconstruction requires consistent node coordinates and junction-terminal definitions between the reference and target configurations. Under these conditions, a single reference electromagnetic simulation provides the admittance data needed to reconstruct the linearized circuit response throughout the external flux sweep.

\subsection{Application to the double-transmon coupler architecture}
\label{sec:DTC_example}
We apply the reconstruction procedure to the DTC architecture discussed in Sec.~\ref{sec:DTC}. The flux-dependent loop consists of two grounded Josephson junctions at nodes $\mathrm{c}_3$ and $\mathrm{c}_4$, connected by a shared junction. Neglecting screening by the geometric loop inductance, the loop potential is written as
\begin{equation}
\begin{aligned}
U(\varphi_3,\varphi_4,\Phi_{\mathrm{ext}})
=
-E_{J3}\cos\varphi_3
-E_{J4}\cos\varphi_4
-E_{J34}\cos\left(
\varphi_3-\varphi_4
-2\pi\frac{\Phi_{\mathrm{ext}}}{\Phi_0}
\right).
\end{aligned}
\label{eq:DTC_loop_potential}
\end{equation}
For convenience, we introduce the equilibrium phase difference across the shared junction,
$\bar\theta=\bar\varphi_3-\bar\varphi_4-2\pi\Phi_{\mathrm{ext}}/\Phi_0$. Minimizing the loop potential with respect to $\varphi_3$ and $\varphi_4$, namely $\partial U/\partial\varphi_3=0$ and $\partial U/\partial\varphi_4=0$, yields the equilibrium conditions:
\begin{align}
E_{J3}\sin\bar\varphi_3
+
E_{J34}\sin\bar\theta
=0, \quad
E_{J4}\sin\bar\varphi_4
-
E_{J34}\sin\bar\theta
=0.
\label{eq:DTC_equilibrium_node4}
\end{align}
For the junction parameters considered here, the equilibrium phases continuously evolving from $\bar\varphi_3=\bar\varphi_4=0$ at zero flux are given by
\begin{equation}
\begin{aligned}
\bar\varphi_3
=
-\arcsin\left(
\frac{E_{J34}}{E_{J3}}
\sin\bar\theta
\right),\quad
\bar\varphi_4
=
\arcsin\left(
\frac{E_{J34}}{E_{J4}}
\sin\bar\theta
\right).
\end{aligned}
\label{eq:DTC_equilibrium_phases}
\end{equation}
Substituting these expressions into the definition of $\bar\theta$ yields
\begin{equation}
\begin{aligned}
\bar\theta
+
\arcsin\left(
\frac{E_{J34}}{E_{J3}}
\sin\bar\theta
\right)
+
\arcsin\left(
\frac{E_{J34}}{E_{J4}}
\sin\bar\theta
\right)
+
2\pi\frac{\Phi_{\mathrm{ext}}}{\Phi_0}
=0.
\end{aligned}
\label{eq:DTC_theta_from_flux}
\end{equation}
We solve Eq.~\eqref{eq:DTC_theta_from_flux} numerically using the Josephson energies in Table~\ref{tab:DTC_parameters}, selecting the stable equilibrium branch connected continuously to the zero-flux minimum. The corresponding node phases are solved from Eq.~\eqref{eq:DTC_equilibrium_phases}.
The three flux-dependent inverse Josephson inductances are then
\begin{equation}
\begin{aligned}
L_{J3}^{-1}
=
\frac{E_{J3}}{\varphi_0^2}
\cos\bar\varphi_3,\quad
L_{J4}^{-1}
=
\frac{E_{J4}}{\varphi_0^2}
\cos\bar\varphi_4,\quad
L_{J34}^{-1}
=
\frac{E_{J34}}{\varphi_0^2}
\cos\bar\theta.
\end{aligned}
\label{eq:DTC_flux_inductance}
\end{equation}
In the absence of external flux, the equilibrium phases are evaluated as $\bar\theta=\bar\varphi_3=\bar\varphi_4=0$. Therefore, the corresponding inductances are given by $L_J=\varphi_0^2/E_J$.
For $0\leq\Phi_{\mathrm{ext}}/\Phi_0\leq0.5$, the equilibrium phase $\bar\theta$ evolves from $0$ to $-\pi$, while $\bar\varphi_3$ and $\bar\varphi_4$ remain within $(-\pi/2,\pi/2)$. Consequently, the inverse inductances of the two grounded junctions remain positive, whereas the shared-junction inverse inductance changes sign at $\bar\theta=-\pi/2$. Using the parameters in Table~\ref{tab:DTC_parameters}, this occurs at $\Phi_{\mathrm{ext}}/\Phi_0\simeq0.3194$.
At this bias, the direct inductive coupling contribution of the shared junction vanishes. This condition differs from the cancellation of the total exchange coupling between the two coupler bare modes, which also includes capacitive contributions. For the configuration with an additional $2\,\mathrm{fF}$ capacitance across the shared junction, the exchange-cancellation point occurs at $\Phi_{\mathrm{ext}}/\Phi_0=0.3095$, as shown in Fig.~\ref{fig:DTC}.
\begin{table}[htbp]
\centering
\caption{Zero-flux Josephson junction parameters obtained from the critical currents reported in Table~I of Ref.~\citenum{li2024realization}.}
\label{tab:DTC_parameters}
\begin{tabular}{lccccc}
\hline
Junction
& $\mathrm{q}_1$--gnd
& $\mathrm{q}_2$--gnd
& $\mathrm{c}_3$--gnd
& $\mathrm{c}_4$--gnd
& $\mathrm{c}_3$--$\mathrm{c}_4$ \\
\hline
$E_J/h$ (GHz)
& 12.9777 & 15.8584 & 23.7057 & 23.6809 & 5.1255 \\
$L_J(\Phi_{\rm ext}=0)$ (nH)
& 12.5955 & 10.3076 & 6.8955 & 6.9027 & 31.8921 \\
\hline
\end{tabular}
\end{table}

The four-port electromagnetic model includes all five Josephson junction inductances. For the node ordering $(\mathrm{q}_1,\mathrm{q}_2,\mathrm{c}_3,\mathrm{c}_4)$ and the junction ordering of Table~\ref{tab:DTC_parameters}, the branch--node incidence matrix is
\begin{equation}
\mathbf B=
\begin{pmatrix}
1&0&0&0\\
0&1&0&0\\
0&0&1&0\\
0&0&0&1\\
0&0&1&-1
\end{pmatrix}.
\end{equation}
Applying Eq.~\eqref{eq:junction_node_inductance}, the junction contribution to the inverse inductance matrix becomes
\begin{equation}
\bigl(\mathbf L^{-1}\bigr)_{\!J}(\Phi_{\mathrm{ext}})
=
\begin{pmatrix}
L_{J1}^{-1}&0&0&0\\
0&L_{J2}^{-1}&0&0\\
0&0&L_{J3}^{-1}+L_{J34}^{-1}&-L_{J34}^{-1}\\
0&0&-L_{J34}^{-1}&L_{J4}^{-1}+L_{J34}^{-1}
\end{pmatrix}.
\label{eq:DTC_full_KJ}
\end{equation}
Here, $L_{J1}$ and $L_{J2}$ remain fixed, and only the lower-right $2\times2$ coupler block varies with external flux.
For each fixed additional shunt capacitance $C^{\mathrm{add}}_{\mathrm{c}_3\mathrm{c}_4}$, the reference admittance $\mathbf Y_{\mathrm{ref}}(\omega)$ is obtained from the zero-flux four-port electromagnetic model, including the corresponding shunt capacitance and all five linearized junction inductances. Substituting Eq.~\eqref{eq:DTC_full_KJ} into the general reconstruction formula, Eq.~\eqref{eq:general_Y_reconstruction}, with $\Phi_{\mathrm{ext}}=0$ as the reference bias yields the flux-dependent admittance matrix used in the Y-EPR analysis of Sec.~\ref{sec:DTC}.

\section{Multiport admittance reduction}
\label{sec:admittance_reduction}
\setcounter{equation}{0}
\setcounter{figure}{0}
\setcounter{table}{0}

In this appendix, we establish a general framework for multiport admittance reduction, enabling the electromagnetic response of selected circuit degrees of freedom to be derived from that of the complete circuit while retaining the linear influence of the surrounding network. We first present the general formulation and then apply it to the $3\times3$ two-dimensional qubit array studied in Sec.~\ref{sec:grid_app}, reducing the full qubit--coupler network to an effective nine-qubit subsystem.

\subsection{General formulation of multiport admittance reduction}

Consider a superconducting circuit characterized by an $m\times m$ frequency-dependent admittance matrix $\mathbf Y(\omega)$ obtained from electromagnetic simulation. The port-current and port-voltage vectors satisfy
\begin{equation}
\mathbf I(\omega)=\mathbf Y(\omega)\mathbf V(\omega).
\end{equation}
To characterize a selected subsystem, we partition the ports into two sets: $A$, comprising the $n$ ports to be retained ($n<m$), and $B$, comprising the remaining $m-n$ ports. After consistently reordering the port coordinates, the admittance relation becomes
\begin{equation}
\begin{pmatrix}
\mathbf I_A\\
\mathbf I_B
\end{pmatrix}
=
\begin{pmatrix}
\mathbf Y_{AA} & \mathbf Y_{AB}\\
\mathbf Y_{BA} & \mathbf Y_{BB}
\end{pmatrix}
\begin{pmatrix}
\mathbf V_A\\
\mathbf V_B
\end{pmatrix},
\label{eq:admittance_partition}
\end{equation}
where the frequency dependence is implicit. The diagonal blocks $\mathbf Y_{AA}$ and $\mathbf Y_{BB}$ describe the admittance responses within the retained and eliminated port sets, respectively, while the off-diagonal blocks $\mathbf Y_{AB}$ and $\mathbf Y_{BA}$ encode their mutual electromagnetic coupling.

To incorporate the eliminated ports as internal circuit degrees of freedom, we impose $\mathbf I_B=\mathbf 0$, corresponding to the absence of external current injection at these ports. The second block row of Eq.~\eqref{eq:admittance_partition} then yields
$\mathbf V_B=
-\mathbf Y_{BB}^{-1}\mathbf Y_{BA}\mathbf V_A$,
provided that $\mathbf Y_{BB}$ is invertible. Substituting this relation into the first block row gives $\mathbf I_A(\omega)=\mathbf Y_{\mathrm{eff}}(\omega)\mathbf V_A(\omega)$, where
\begin{equation}
\mathbf Y_{\mathrm{eff}}(\omega)
=
\mathbf Y_{AA}(\omega)
-
\mathbf Y_{AB}(\omega)
\mathbf Y_{BB}^{-1}(\omega)
\mathbf Y_{BA}(\omega).
\label{eq:port_reduction}
\end{equation}
This Schur-complement operation, known as Kron reduction in circuit-network theory\cite{dorfler2013kron}, reduces the original $m\times m$ admittance matrix to an effective $n\times n$ representation that exactly reproduces the terminal response at the retained ports under the specified boundary condition, at frequencies where the reduction is well defined.

The second term in Eq.~\eqref{eq:port_reduction} incorporates the electromagnetic response mediated by the eliminated degrees of freedom, distinguishing $\mathbf Y_{\mathrm{eff}}(\omega)$ from the principal submatrix $\mathbf Y_{AA}(\omega)$. Because the reduction is performed independently at each frequency, the frequency-dependent influence of the surrounding network is preserved. The eliminated degrees of freedom are thus incorporated implicitly into the effective admittance rather than physically removed from the circuit.

Importantly, the choice of retained ports is not restricted to a particular subsystem size or circuit topology. A single retained port yields the driving-point admittance, as used in boundary-admittance quantization\cite{bakr2026boundary}, whereas two retained ports provide an effective two-port representation. More generally, an arbitrary subset of $n$ ports defines an effective multiport description of the corresponding subsystem. Within the Y-EPR framework, the reduced admittance matrix $\mathbf Y_{\mathrm{eff}}(\omega)$ serves as the input to the modal and energy-participation analysis described in Sec.~\ref{section:EPRs_Y}, enabling the reconstruction of effective bare-mode frequencies and coupling strengths associated with the retained circuit coordinates. The excitation-conserving and counter-rotating coupling coefficients are then given by
\begin{equation}
g_{ij}^{\Delta,\mathrm{eff}}
=
g_{ij}^{C,\mathrm{eff}}
-
g_{ij}^{L,\mathrm{eff}},
\qquad
g_{ij}^{\Sigma,\mathrm{eff}}
=
g_{ij}^{C,\mathrm{eff}}
+
g_{ij}^{L,\mathrm{eff}},
\label{eq:effective_pair_coupling}
\end{equation}
consistent with the bare-mode Hamiltonian convention introduced in the main text.

Although the admittance reduction preserves the linear terminal response, the eliminated degrees of freedom can introduce additional frequency dispersion into $\mathbf Y_{\mathrm{eff}}(\omega)$. The reconstruction of a frequency-independent effective Hamiltonian therefore requires an appropriate selection of relevant normal modes and remains subject to the validity of the effective circuit description discussed in Sec.~\ref{section:EPRs_Y}. The reconstructed parameters are consequently interpreted with respect to the chosen subsystem, frequency range, and boundary conditions.

\subsection{Application to the $3\times3$ qubit array}

We apply the above formulation to the two-dimensional superconducting device studied in Sec.~\ref{sec:grid_app}, comprising nine qubits arranged in a $3\times3$ grid and interconnected by twelve double-transmon couplers (DTCs). The complete electromagnetic model is characterized using 33 lumped ports, one for each qubit and each of the 24 transmon nodes forming the 12 DTCs. Including the flux-dependent Josephson inductances of the constituent junctions, the resulting frequency-dependent $33\times33$ admittance matrix $\mathbf Y(\omega)$ captures the collective linear electromagnetic response of the entire system.

To construct an effective nine-qubit description, we assign the nine qubit ports to set $A$ and the 24 coupler ports to set $B$. The full admittance matrix is accordingly partitioned as
$\mathbf Y(\omega)
=
\begin{pmatrix}
\mathbf Y_{AA} & \mathbf Y_{AB}\\
\mathbf Y_{BA} & \mathbf Y_{BB}
\end{pmatrix}$,
where $\mathbf Y_{AA}$ and $\mathbf Y_{BB}$ have dimensions $9\times9$ and $24\times24$, respectively, and the cross blocks $\mathbf Y_{AB}$ and $\mathbf Y_{BA}$ have dimensions $9\times24$ and $24\times9$. Applying Eq.~\eqref{eq:port_reduction} eliminates the coupler port variables and yields an effective $9\times9$ admittance matrix $\mathbf Y_{\mathrm{eff}}(\omega)$. This reduced representation explicitly retains all nine qubit coordinates while incorporating the frequency-dependent linear response of the couplers.

Applying the Y-EPR workflow to the reduced admittance matrix enables the reconstruction of the effective linear bare-mode Hamiltonian of the nine-qubit subsystem, including the effective qubit frequencies and the capacitive and inductive coupling contributions. In particular, the excitation-conserving coupling coefficients obtained within this common nine-qubit representation can be assembled into a symmetric coupling matrix,
\begin{equation}
\mathbf g^{\Delta,\mathrm{eff}}
=
\begin{pmatrix}
0 & g_{12}^{\Delta,\mathrm{eff}} & \cdots & g_{19}^{\Delta,\mathrm{eff}}\\
g_{12}^{\Delta,\mathrm{eff}} & 0 & \cdots & g_{29}^{\Delta,\mathrm{eff}}\\
\vdots & \vdots & \ddots & \vdots\\
g_{19}^{\Delta,\mathrm{eff}} & g_{29}^{\Delta,\mathrm{eff}} & \cdots & 0
\end{pmatrix}.
\label{eq:grid_effective_coupling_matrix}
\end{equation}
The off-diagonal elements characterize the effective exchange interactions between qubits, incorporating both direct electromagnetic coupling and contributions mediated by the eliminated coupler degrees of freedom. Unlike coefficients obtained from independently reduced two-port representations, all entries of this matrix are reconstructed within the same effective nine-qubit Hamiltonian.

The reduction to nine qubit ports represents one particular choice of subsystem rather than a restriction of the approach. Alternative port selections can be used to retain selected qubits, individual couplers, or composite qubit--coupler subsystems, depending on the physical quantities of interest. Further reduction to a selected qubit pair is also possible when an effective two-port description is desired. All such representations can be derived from the same full multiport admittance dataset without additional electromagnetic simulations for each port selection.

By combining global electromagnetic modeling with subsystem-selective admittance reduction, Y-EPR enables targeted Hamiltonian reconstruction at different levels of circuit abstraction from a common electromagnetic characterization. For interconnected superconducting circuits, this capability provides a systematic route to resolving intended interactions, residual long-range couplings, and unwanted coupling pathways while retaining the linear electromagnetic influence of the surrounding network.

\section{Validation of Linear Hamiltonian Reconstruction}
\label{sec:verification}
\setcounter{equation}{0}
\setcounter{figure}{0}
\setcounter{table}{0}

We validate the linear Hamiltonian reconstruction of Y-EPR
at two complementary levels. First, we benchmark the separate
reconstruction of capacitive and inductive coupling strengths
against exact analytical results for a hybrid-coupled
lumped-element circuit across different detuning and
hybridization regimes. Second, we benchmark the reconstructed
exchange interactions in realistic electromagnetic device layouts
against established spectral estimates under matched
electromagnetic modeling conditions.

\subsection{Validation against an exact hybrid-coupled circuit model}
\label{sec:two_lc_benchmark}

\begin{figure}[!htbp]
    \centering
    \includegraphics[width=\linewidth]{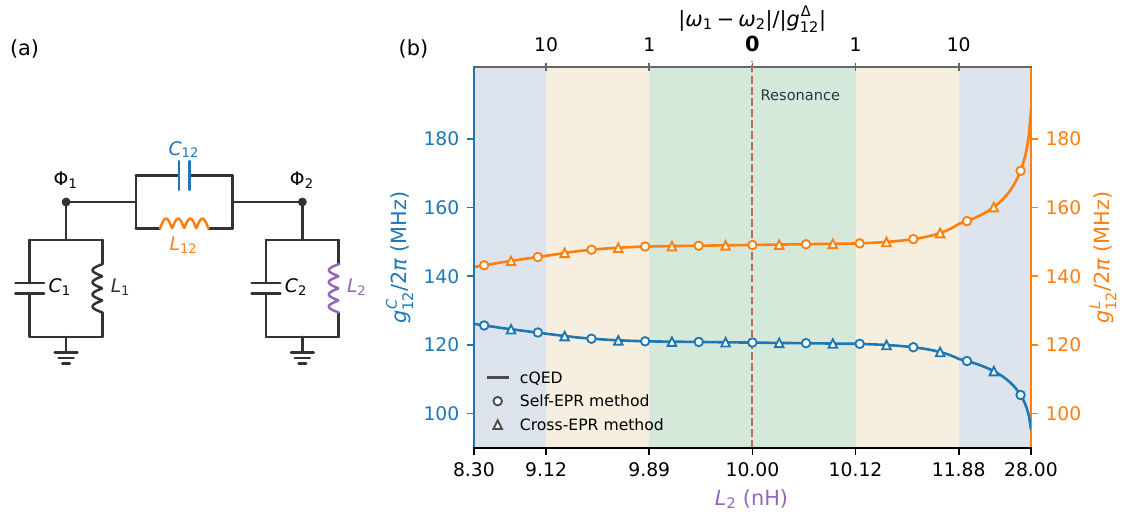}
    \caption{
    \textbf{Validation of individual coupling contributions
    across different detuning regimes.}
    (a) Hybrid-coupled LC circuit with parallel capacitive
    ($C_{12}$, blue) and inductive ($L_{12}$, orange)
    interaction channels. The inductance $L_2$ (purple) is
    varied to tune the bare-mode detuning.
    (b) Capacitive and inductive coupling strengths,
    $g^C_{12}/(2\pi)$ (blue, left axis) and
    $g^L_{12}/(2\pi)$ (orange, right axis), as functions
    of $L_2$ over the range $8.30$--$28.00\,\mathrm{nH}$,
    displayed on identical vertical scales.
    Solid curves represent the exact circuit-QED (cQED)
    results from Eq.~\eqref{eq:two_lc_reference}, while
    circles and triangles denote the \textit{self-EPR method} and \textit{cross-EPR
    method}, respectively.
    The upper axis indicates the detuning-to-exchange-coupling
    ratio $\mathcal{D}=|\omega_1-\omega_2|/|g^\Delta_{12}|$,
    where $g^\Delta_{12}=g^C_{12}-g^L_{12}$.
    The red dashed line marks bare-mode resonance
    ($\mathcal{D}=0$, $L_2=10.00\,\mathrm{nH}$).
    The shaded regions distinguish the near-resonant
    ($\mathcal{D}\leq1$, green), intermediate-detuning
    ($1<\mathcal{D}\leq10$, cream), and dispersive
    ($\mathcal{D}>10$, blue) regimes.
    The nonuniform horizontal scale expands the vicinity
    of resonance.
    Both Y-EPR methods reproduce the analytical capacitive
    and inductive coupling strengths throughout the
    investigated detuning regimes.}
    \label{fig:two_lc_benchmark}
\end{figure}

A central capability of Y-EPR is the separate reconstruction
of capacitive and inductive coupling contributions to the linear
bare-mode Hamiltonian, rather than merely their net contribution
to excitation exchange. To validate this capability against an
exact analytical reference, we consider the hybrid-coupled LC
circuit shown in Fig.~\ref{fig:two_lc_benchmark}(a).
Each node comprises a shunt capacitance $C_i$ and inductance
$L_i$ ($i=1,2$), while the two nodes are interconnected through
parallel capacitive and inductive branches, $C_{12}$ and $L_{12}$.

Direct canonical quantization of the circuit, retaining both
excitation-conserving and counter-rotating interactions without
invoking the rotating-wave approximation (RWA), yields the
capacitive and inductive coupling strengths
\begin{align}
g^C_{12}
&=
\left[
\frac{(L_1^{-1}+L_{12}^{-1})
      (L_2^{-1}+L_{12}^{-1})}
{(C_1+C_{12})(C_2+C_{12})}
\right]^{1/4} \frac{C_{12}}
{2\sqrt{C_1C_2+C_{12}(C_1+C_2)}},
\nonumber\\
g^L_{12}
&=
\left[
\frac{(C_1+C_{12})(C_2+C_{12})}
{(L_1^{-1}+L_{12}^{-1})
 (L_2^{-1}+L_{12}^{-1})}
\right]^{1/4} \frac{1}
{2L_{12}\sqrt{C_1C_2+C_{12}(C_1+C_2)}}.
\label{eq:two_lc_reference}
\end{align}
These expressions provide exact reference values for the
individual coupling contributions in the specified bare-mode
representation. The bare-mode frequencies can likewise be
obtained analytically from the circuit matrices and used as
reference values for benchmarking. Here, we focus on the
coupling strengths, which directly resolve the underlying
interaction mechanisms.

For the numerical benchmark, we choose
$C_1=C_2=100\,\mathrm{fF}$,
$C_{12}=5\,\mathrm{fF}$,
$L_1=10\,\mathrm{nH}$, and
$L_{12}=160\,\mathrm{nH}$.
The inductance $L_2$ is varied from $8.30$ to
$28.00\,\mathrm{nH}$, passing through bare-mode resonance
at $L_2=10.00\,\mathrm{nH}$ and spanning different detuning
and hybridization regimes on either side of resonance.

To reproduce the admittance-based reconstruction procedure
used for full-wave electromagnetic data, we numerically
sample the exact two-port admittance matrix
$\mathbf{Y}(\omega)
=
\mathrm{j}\omega\mathbf{C}
+{\mathbf{L}^{-1}}/{(\mathrm{j}\omega)}$,
with both port voltages referenced to ground.
The normal-mode frequencies, generalized energy
participation ratios, and modal sign factors are extracted
from the sampled admittance, and the coupling strengths
are independently reconstructed using the \textit{self-EPR method} and
\textit{cross-EPR method}.

As shown in Fig.~\ref{fig:two_lc_benchmark}(b), both
reconstruction methods reproduce the exact analytical
results for $g^C_{12}$ and $g^L_{12}$ throughout the
investigated parameter range. The agreement persists
from the dispersive regime through intermediate detuning
to near-resonant and resonant configurations, including
the vicinity of bare-mode resonance, where the normal
modes are strongly hybridized and a dispersive
perturbative treatment is no longer applicable.
These results demonstrate that the reconstruction accuracy
of either Y-EPR method does not rely on a large bare-mode
detuning within the investigated circuit model.

The choice of a two-mode circuit is motivated solely by analytical transparency rather than any restriction of the Y-EPR formulation. As established in Sec.~\ref{sec:linear_derivation}, the reconstruction relations hold for an arbitrary number of coupled circuit degrees of freedom, irrespective of the bare-mode detuning or linear coupling strength, within the validity of the underlying quadratic circuit description.

\subsection{Validation using realistic electromagnetic device layouts}

We next assess the practical accuracy of Y-EPR in realistic
electromagnetic structures, including circuits containing
distributed elements and coupler-mediated interactions.
Unlike the lumped-element benchmark, an independent and
generally applicable reference for separately extracting
capacitive and inductive coupling contributions across
arbitrary detuning and coupling regimes is not readily
available for distributed electromagnetic structures.
We therefore adopt the established avoided-crossing
method~\cite{molavi2026extracting} as a reference for
benchmarking the reconstructed net exchange coupling.

For each matched benchmark, Y-EPR and the spectral reference
are evaluated using the same electromagnetic solver,
device layout, and underlying admittance response.
This common electromagnetic basis isolates differences
arising from the coupling extraction procedures rather
than from the electromagnetic models themselves.

For two modes that are spectrally isolated from the
remaining modes, and in the weak-coupling regime where
the RWA is valid, the normal-mode frequency splitting
is given by
\begin{align}
\Omega_+-\Omega_-
\simeq
\sqrt{(\omega_m-\omega_n)^2
+4(g^\Delta_{mn})^2}.
\end{align}

At bare-mode resonance, the splitting reduces to
approximately $2|g^\Delta_{mn}|$.
With consistently defined port-voltage orientations,
the sign of the exchange coupling can additionally
be inferred from the relative phases of the two normal
modes. Denoting the in-phase and out-of-phase normal-mode
frequencies by $f_{\mathrm{in}}$ and $f_{\mathrm{out}}$,
respectively, the signed spectral estimate is
\begin{align}
\frac{g^\Delta_{mn}}{2\pi}
\simeq
\frac{f_{\mathrm{in}}-f_{\mathrm{out}}}{2}.
\end{align}

The normal-mode frequencies entering the spectral estimate
are determined directly from the electromagnetic admittance
through the resonance condition
$\det[\mathbf{Y}(\omega)]=0$ in the lossless approximation,
without reconstructing the bare-mode Hamiltonian.
The Josephson parameters are deliberately adjusted to bring
the relevant bare modes into resonance or sufficiently
close to resonance, such that the residual detuning is
negligible relative to the coupling-induced splitting.
Importantly, these near-resonance, weak-coupling, and
mode-isolation conditions are imposed by the spectral
reference, not by the Y-EPR reconstruction framework.

\begin{figure*}[htbp]
    \centering
    \includegraphics[width=\textwidth]{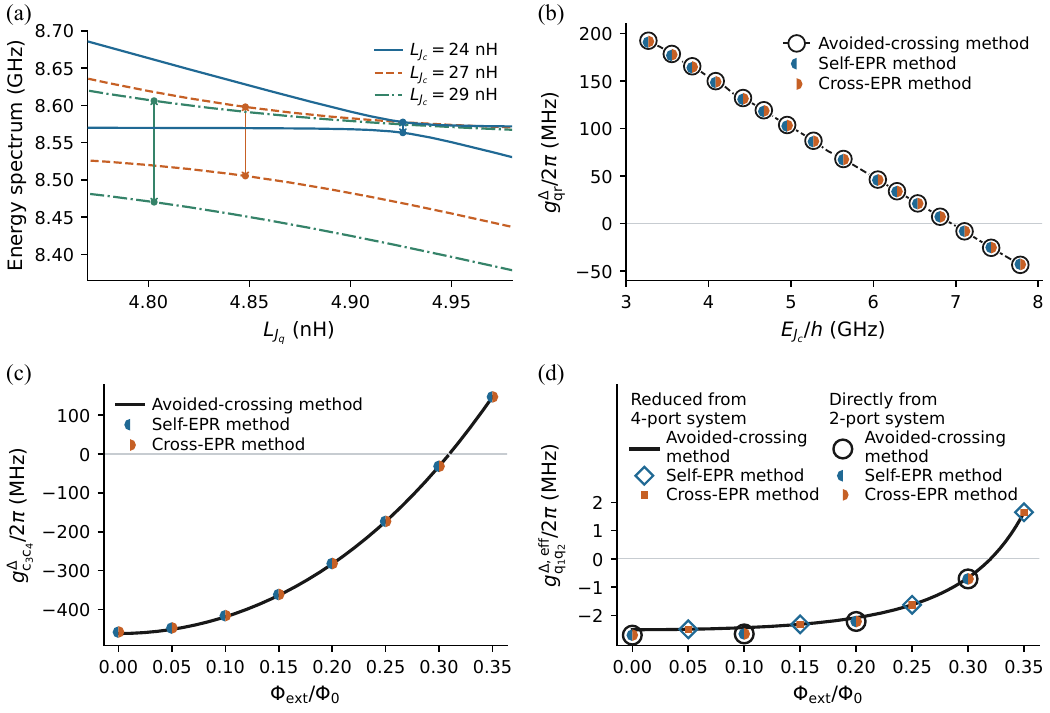}
    \caption{
    \textbf{Validation of reconstructed exchange couplings
    in realistic electromagnetic device layouts.}
    (a,b) Hybrid-coupled qubit--resonator architecture
    investigated in Sec.~2.2, incorporating a distributed
    coplanar-waveguide resonator.
    (a) Normal-mode spectra as functions of the qubit
    junction inductance $L_{Jq}$ for three representative
    coupling-junction inductances,
    $L_{Jc}=24$, $27$, and $29\,\mathrm{nH}$.
    Vertical markers indicate the frequency splittings
    used to extract the exchange coupling near resonance.
    (b) Signed qubit--resonator exchange coupling
    $g^\Delta_{\mathrm{qr}}/(2\pi)$ as a function of
    the coupling-junction Josephson energy $E_{Jc}/h$,
    comparing the self-EPR and cross-EPR reconstructions
    with the avoided-crossing estimates.
    (c,d) Double-transmon coupler (DTC) architecture
    investigated in Sec.~\ref{sec:DTC}.
    (c) Flux-dependent internal exchange coupling
    $g^\Delta_{\mathrm{c}_3\mathrm{c}_4}/(2\pi)$
    obtained from a two-port electromagnetic model
    retaining the three DTC junction inductances.
    (d) Effective qubit--qubit exchange coupling
    $g^{\Delta,\mathrm{eff}}_{\mathrm{q}_1\mathrm{q}_2}/(2\pi)$
    reconstructed from the reduced four-port admittance
    and compared with results obtained directly from
    two-port electromagnetic simulations at
    $\Phi_{\mathrm{ext}}/\Phi_0=0$, $0.1$, $0.2$, and $0.3$.
    In (b)--(d), blue and orange denote the self-EPR
    and cross-EPR methods, respectively, while black
    curves and open circles represent the corresponding
    spectral reference estimates.
    In (d), diamonds and squares denote the self-EPR
    and cross-EPR reconstructions from the reduced
    four-port admittance, respectively; the circular
    markers correspond to the direct two-port results.}
    \label{fig:DTC_YEPR_verification}
\end{figure*}

\textit{Hybrid-coupled qubit--resonator exchange.}
We first consider the hybrid-coupled qubit--resonator
architecture investigated in Sec.~\ref{sec:QR}.
Unlike the frequency-independent lumped-element circuit, this architecture
incorporates a distributed coplanar-waveguide resonator
and thus provides a benchmark of the Y-EPR reconstruction
in the presence of distributed electromagnetic elements.
For a given coupling-junction inductance $L_{Jc}$,
we sweep the qubit junction inductance $L_{Jq}$ to bring
the qubit and resonator bare modes into resonance.
Fig.~\ref{fig:DTC_YEPR_verification}(a) illustrates
the resulting normal-mode spectra for three representative
values of $L_{Jc}$.
The corresponding frequency splittings, together with
the relative modal phases, provide signed spectral
estimates of the qubit--resonator exchange coupling.
Repeating this procedure for different coupling-junction
inductances enables a systematic comparison with the
exchange coefficients reconstructed using both Y-EPR
methods under matched resonance conditions.

As shown in Fig.~\ref{fig:DTC_YEPR_verification}(b),
both reconstruction methods closely reproduce the
spectral estimates, including the suppression and
subsequent sign reversal of the exchange coupling as
the inductive contribution is varied relative to its
capacitive counterpart.
This agreement demonstrates the practical accuracy of
both Y-EPR methods for reconstructing exchange interactions
in circuits containing distributed electromagnetic
elements, within the validity of the effective circuit
description.

\textit{Internal DTC exchange.}
We next consider the DTC architecture investigated in
Sec.~\ref{sec:DTC}, retaining the physical layout of
Fig.~\ref{fig:DTC}(a) while adjusting the Josephson
energies to facilitate the near-resonance conditions
required by the spectral reference.
Specifically, we adopt a symmetric DTC configuration
with $E_{J3}/h=E_{J4}/h=23.7\,\mathrm{GHz}$ and
$E_{J34}/h=5.125455\,\mathrm{GHz}$.
The corresponding flux-dependent Josephson inductances
are evaluated following Appendix~\ref{sec:DTC_app},
with representative values listed in
Table~\ref{tab:symmetric_DTC_inductances}.
The internal exchange coupling between the two
constituent transmons is characterized using a two-port
electromagnetic model with ports assigned to nodes
$c_3$ and $c_4$.
The three DTC junction inductances are retained,
while no junction inductances or ports are assigned
to the qubit junctions.
The symmetric Josephson parameters yield
$L_{J3}=L_{J4}$ throughout the flux sweep, facilitating
near-resonant operation of the two coupler bare modes.

Fig.~\ref{fig:DTC_YEPR_verification}(c) shows that
both the self-EPR and cross-EPR methods closely
reproduce the signed spectral estimates, capturing
the flux dependence and sign reversal of the internal
exchange coupling.

\textit{Effective qubit--qubit exchange.}
To benchmark the reconstruction of coupler-mediated
interactions, we consider the complete qubit--DTC--qubit
circuit, retaining the same DTC parameters and setting
$E_{J1}/h=E_{J2}/h=13\,\mathrm{GHz}$ to bring the
two qubit bare modes close to resonance.
Following Appendix~\ref{sec:admittance_reduction},
we eliminate the two coupler port variables from
the full four-port admittance and reconstruct the
effective qubit--qubit exchange coupling from the
resulting two-port response.
This reduced representation retains the linear
electromagnetic influence of the coupler without
explicitly retaining its port variables.

As an additional validation of subsystem-selective
admittance reduction, we perform direct two-port
electromagnetic simulations with ports assigned only
to the two qubits at the four flux biases listed in
Table~\ref{tab:symmetric_DTC_inductances}, retaining
the same device geometry and Josephson inductances
as in the four-port model.

\begin{table*}[htbp]
    \centering
    \caption{
    Flux-dependent junction parameters of the symmetric
    DTC used in the direct two-port electromagnetic
    simulations.
    The effective Josephson energies and linearized
    inductances are related by
    $E_{Jj}^{\mathrm{eff}}=\varphi_0^2/L_{Jj}$
    for $j=3,4,34$, with the inductances evaluated
    using Eq.~\eqref{eq:DTC_flux_inductance}.
    }
    \label{tab:symmetric_DTC_inductances}
    \begin{tabular}{@{}crrrrrr@{}}
        \toprule
        $\Phi_{\mathrm{ext}}/\Phi_0$ &
        \multicolumn{3}{c}{Effective Josephson energy (GHz)} &
        \multicolumn{3}{c}{Linearized inductance (nH)} \\
        \cmidrule(lr){2-4}\cmidrule(lr){5-7}
        & $E_{J3}^{\mathrm{eff}}/h$
        & $E_{J4}^{\mathrm{eff}}/h$
        & $E_{J34}^{\mathrm{eff}}/h$
        & $L_{J3}$
        & $L_{J4}$
        & $L_{J34}$ \\
        \midrule
        0.0 & 23.700000 & 23.700000 & 5.125455
            & 6.897110 & 6.897110 & 31.892100 \\
        0.1 & 23.598055 & 23.598055 & 4.631248
            & 6.926906 & 6.926906 & 35.295345 \\
        0.2 & 23.350496 & 23.350496 & 3.134638
            & 7.000344 & 7.000344 & 52.146856 \\
        0.3 & 23.147097 & 23.147097 & 0.606946
            & 7.061858 & 7.061858 & 269.317950 \\
        \bottomrule
    \end{tabular}
\end{table*}

As shown in Fig.~\ref{fig:DTC_YEPR_verification}(d),
both Y-EPR reconstructions closely follow the signed
spectral estimates. Moreover, the effective coupling strengths reconstructed
from the reduced four-port admittance and the directly
simulated two-port admittance exhibit consistent flux
dependences.
This agreement supports the practical reliability of
subsystem-selective Hamiltonian reconstruction through
multiport admittance reduction, without requiring
dedicated electromagnetic simulations for each port
selection.

Together, the two levels of validation establish
complementary aspects of Y-EPR linear Hamiltonian
reconstruction. The exact circuit benchmark verifies
the separate reconstruction of capacitive and inductive
coupling strengths across different detuning and
hybridization regimes, whereas the full-wave
electromagnetic benchmarks demonstrate the practical
accuracy of reconstructed direct and coupler-mediated
exchange interactions under conditions appropriate
for the spectral reference.
Beyond the net exchange coupling accessible through
conventional avoided-crossing analysis, Y-EPR provides
an interaction-resolved description of the linear
bare-mode Hamiltonian, retaining both excitation-conserving
and counter-rotating interactions.

\section{Full-System Bare-Mode Hamiltonian Reconstruction for a DTC-based Two-Dimensional Qubit Grid}
\label{sec:full_bareParameters}
\setcounter{equation}{0}
\setcounter{figure}{0}
\setcounter{table}{0}

This appendix complements the analysis in Sec.~\ref{sec:grid_app} by presenting the reconstructed linear bare-mode Hamiltonian of the complete qubit--coupler network and examining how the resulting interaction structure reflects the physical connectivity and geometric arrangement of its constituent circuit elements.

\subsection{Full-system linear bare-mode Hamiltonian reconstruction}

The $3\times3$ qubit grid comprises nine qubits and twelve DTCs, corresponding to 33 independent circuit coordinates. We consider the two operating configurations presented in Fig.~\ref{fig:grid}, in which the four activated DTCs, $c_{12}$, $c_{34}$, $c_{56}$, and $c_{78}$, are biased at $\Phi_{\mathrm{ext}}/\Phi_0=0$ and $0.5$, respectively, while the remaining DTCs are held at their nominal off-state biases. The corresponding $33\times33$ frequency-dependent admittance matrices are obtained from a single reference electromagnetic dataset following the reconstruction procedure established in Appendix~\ref{sec:DTC_app}. Applying the Y-EPR workflow, we reconstruct the complete set of linear bare-mode parameters, comprising the bare-mode frequencies $\omega_n$ and the individual capacitive and inductive coupling coefficients $g^C_{mn}$ and $g^L_{mn}$. The coupling coefficients are evaluated using the \textit{cross-EPR method}.

\begin{figure}[!htbp]
    \centering
    \includegraphics[width=0.9\linewidth]{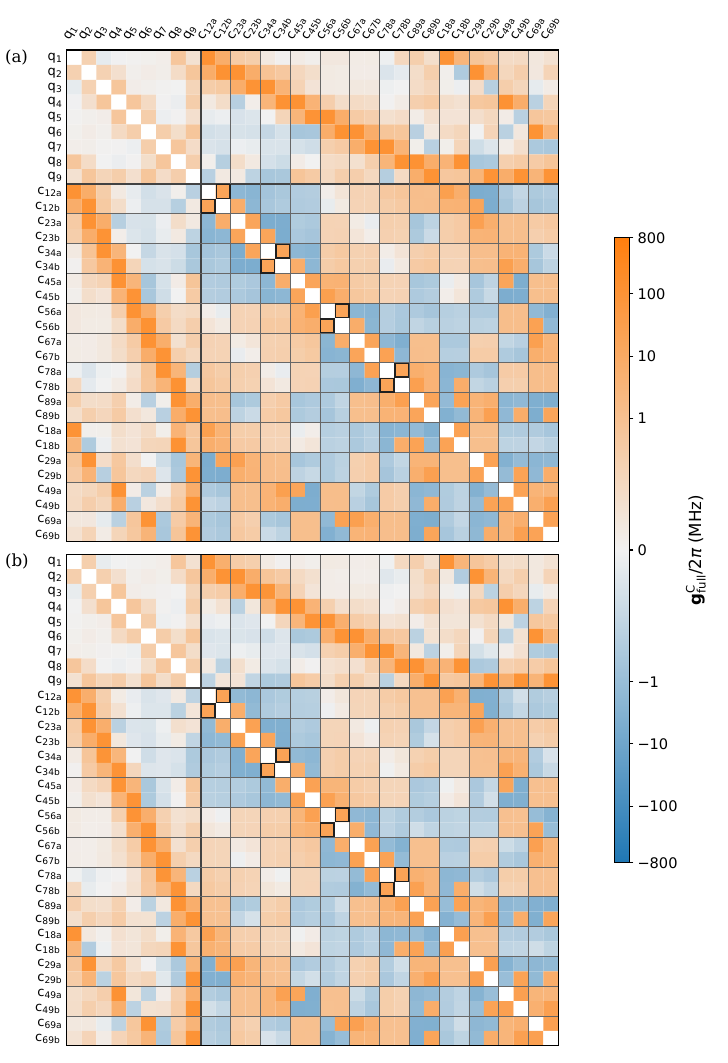}
    \caption{\textbf{Full 33-mode capacitive coupling matrices of the two-dimensional qubit grid.} (a,b) Reconstructed capacitive coupling coefficients $g^C_{mn}/2\pi$ with the four activated DTCs biased at $\Phi_{\mathrm{ext}}/\Phi_0=0$ (upper) and $0.5$ (lower), respectively. The remaining DTCs are held at their nominal off-state biases. Rows and columns follow the same coordinate ordering, comprising the nine qubits followed by the paired transmon nodes of the twelve DTCs. Block boundaries separate the qubit and coupler sectors, and outlined entries identify the internal couplings of the four activated DTCs. Both panels share a common signed color scale, with diagonal entries omitted.}
    \label{fig:full_bare_capacitive}
\end{figure}

\begin{figure}[!htbp]
    \centering
    \includegraphics[width=0.9\linewidth]{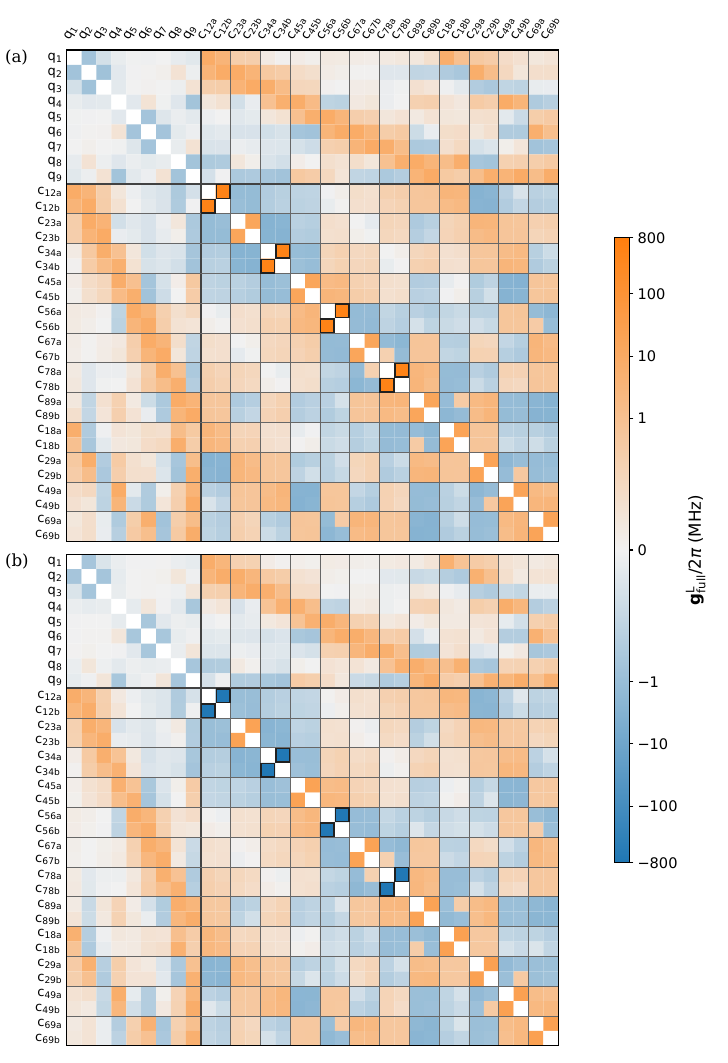}
    \caption{\textbf{Full 33-mode inductive coupling matrices of the two-dimensional qubit grid.} (a,b) Reconstructed inductive coupling coefficients $g^L_{mn}/2\pi$ with the four activated DTCs biased at $\Phi_{\mathrm{ext}}/\Phi_0=0$ (upper) and $0.5$ (lower), respectively. The coordinate ordering, block boundaries, and highlighted entries follow Fig.~\ref{fig:full_bare_capacitive}. Both panels share a common signed color scale, with diagonal entries omitted.}
    \label{fig:full_bare_inductive}
\end{figure}

Table~\ref{tab:full_bare_frequencies} summarizes the reconstructed bare-mode frequencies of all 33 circuit elements for the two operating configurations, while Figures~\ref{fig:full_bare_capacitive} and~\ref{fig:full_bare_inductive} show the corresponding full capacitive and inductive coupling matrices $\mathbf{g}^{C}_{\rm full}$, $\mathbf{g}^{L}_{\rm full}$, respectively. Both matrices follow the block structure introduced in Eq.~\eqref{eq:g_full}, resolving the individual coupling contributions within and between the qubit and coupler sectors.

\begin{table}[!htbp]
    \centering
    \caption{\textbf{Reconstructed bare-mode frequencies of the
    33-mode qubit--coupler network.}
    All frequencies $\omega_n/2\pi$ are given in GHz.
    The indicated flux biases apply to the four activated DTCs,
    while the remaining DTCs are held at their nominal off-state biases.}
    \label{tab:full_bare_frequencies}
    \small
    \renewcommand{\arraystretch}{1.0}
    \setlength{\tabcolsep}{3pt}
    \begin{tabular}{@{}ccc@{\hspace{8pt}}ccc@{\hspace{8pt}}ccc@{\hspace{8pt}}ccc@{}}
        \toprule
        & \multicolumn{2}{c}{$\Phi_{\mathrm{ext}}/\Phi_0$}
        & & \multicolumn{2}{c}{$\Phi_{\mathrm{ext}}/\Phi_0$}
        & & \multicolumn{2}{c}{$\Phi_{\mathrm{ext}}/\Phi_0$}
        & & \multicolumn{2}{c}{$\Phi_{\mathrm{ext}}/\Phi_0$} \\
        \cmidrule(lr){2-3}
        \cmidrule(lr){5-6}
        \cmidrule(lr){8-9}
        \cmidrule(lr){11-12}
        Mode & $0$ & $0.5$
        & Mode & $0$ & $0.5$
        & Mode & $0$ & $0.5$
        & Mode & $0$ & $0.5$ \\
        \midrule
        $q_1$ & 4.196 & 4.196 & $c_{12a}$ & 6.068 & 4.902 & $c_{56a}$ & 6.068 & 4.902 & $c_{18a}$ & 5.503 & 5.503 \\
        $q_2$ & 4.634 & 4.634 & $c_{12b}$ & 6.068 & 4.901 & $c_{56b}$ & 6.069 & 4.903 & $c_{18b}$ & 5.499 & 5.499 \\
        $q_3$ & 4.195 & 4.195 & $c_{23a}$ & 5.502 & 5.502 & $c_{67a}$ & 5.501 & 5.501 & $c_{29a}$ & 5.503 & 5.503 \\
        $q_4$ & 4.634 & 4.634 & $c_{23b}$ & 5.501 & 5.501 & $c_{67b}$ & 5.503 & 5.503 & $c_{29b}$ & 5.499 & 5.499 \\
        $q_5$ & 4.196 & 4.196 & $c_{34a}$ & 6.070 & 4.904 & $c_{78a}$ & 6.067 & 4.900 & $c_{49a}$ & 5.500 & 5.500 \\
        $q_6$ & 4.637 & 4.637 & $c_{34b}$ & 6.066 & 4.900 & $c_{78b}$ & 6.070 & 4.904 & $c_{49b}$ & 5.501 & 5.501 \\
        $q_7$ & 4.197 & 4.197 & $c_{45a}$ & 5.503 & 5.503 & $c_{89a}$ & 5.481 & 5.481 & $c_{69a}$ & 5.499 & 5.499 \\
        $q_8$ & 4.637 & 4.637 & $c_{45b}$ & 5.498 & 5.498 & $c_{89b}$ & 5.500 & 5.500 & $c_{69b}$ & 5.503 & 5.503 \\
        $q_9$ & 4.197 & 4.197 &           &       &       &           &       &       &           &       &       \\
        \bottomrule
    \end{tabular}
\end{table}

Together, the reconstructed bare-mode frequencies and the two coupling matrices fully specify the linear bare-mode Hamiltonian within the retained circuit representation. In particular, both the excitation-conserving and counter-rotating coupling matrices follow directly as
\begin{equation}
\mathbf{g}^{\Delta}_{\rm full}
=
\mathbf{g}^{C}_{\rm full}-\mathbf{g}^{L}_{\rm full},
\qquad
\mathbf{g}^{\Sigma}_{\rm full}
=
\mathbf{g}^{C}_{\rm full}+\mathbf{g}^{L}_{\rm full}.
\end{equation}
Thus, rather than extracting selected interaction parameters, Y-EPR reconstructs the complete linear bare-mode Hamiltonian of the interconnected circuit for different operating configurations from a common electromagnetic characterization.

\subsection{Spatial structure of bare-mode interactions}

Beyond providing a complete set of Hamiltonian parameters, the reconstructed bare-mode interactions establish a quantitative correspondence between the physical layout and the underlying coupling network. To illustrate this correspondence, we examine the qubit--qubit ($Q$--$Q$), coupler--coupler ($C$--$C$), and qubit--coupler ($Q$--$C$) sectors of the reconstructed exchange coupling matrix.

As discussed in Sec.~\ref{sec:grid_app}, the spatial hierarchy of direct qubit--qubit interactions in Fig.~\ref{fig:grid}(c,d) closely reflects the topology of the two-dimensional qubit grid, with the dominant coupling entries corresponding to nearest-neighbor qubit pairs. Here, we extend this analysis to the coupler--coupler and qubit--coupler sectors, which reveal additional interaction channels associated with the interconnected circuit geometry.

\begin{figure}[!htbp]
    \centering
    \includegraphics[width=\linewidth,height=\textheight,keepaspectratio]{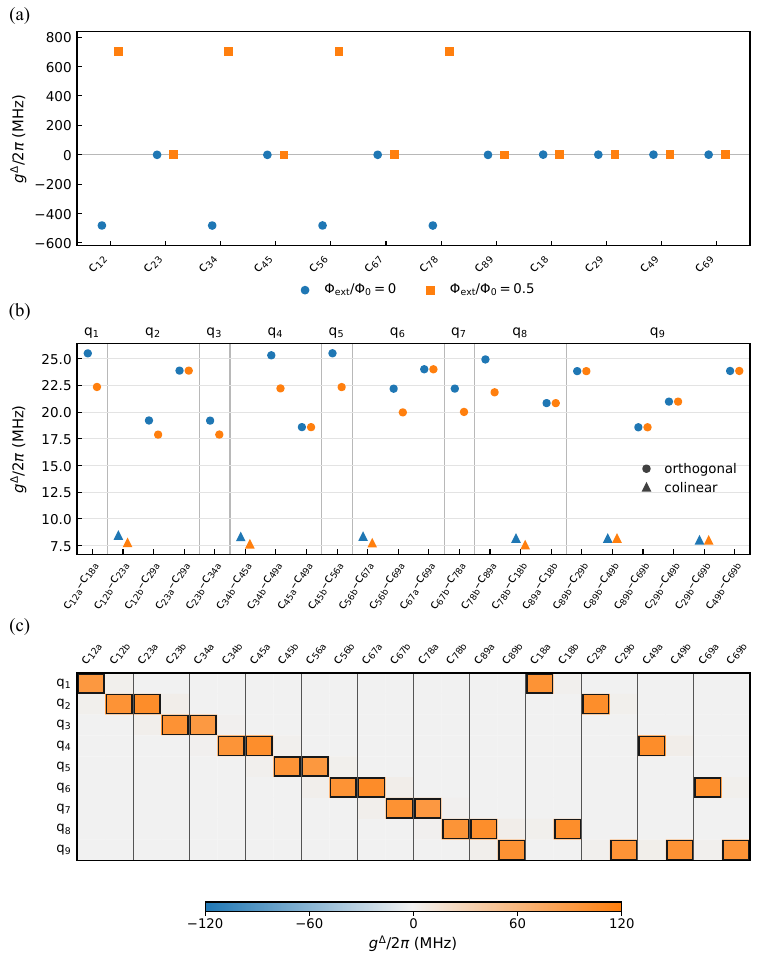}
    \caption{\textbf{Spatial structure of coupler--coupler and qubit--coupler exchange interactions.} (a) Internal exchange coupling between the two constituent transmon nodes of each of the twelve DTCs. Blue circles and orange squares correspond to activated-DTC biases of $\Phi_{\mathrm{ext}}/\Phi_0=0$ and $0.5$, respectively. (b) Exchange interactions between nodes of distinct DTCs located at common qubit endpoints. The lower and upper axes identify the corresponding node pairs and their shared qubits, respectively. Colors follow (a), while circles and triangles denote orthogonal ($90^\circ$) and collinear ($180^\circ$) arrangements of the corresponding coupling links. (c) Qubit--coupler exchange coupling matrix for the operating configuration with the activated DTCs biased at $\Phi_{\mathrm{ext}}/\Phi_0=0.5$. In each column, the outlined entry identifies the qubit with the largest exchange coupling magnitude to the corresponding DTC node.}
    \label{fig:bare_exchange_blocks}
\end{figure}

The coupler--coupler sector encompasses both the internal exchange within each DTC and the parasitic exchange between distinct DTCs. Fig.~\ref{fig:bare_exchange_blocks}(a) presents the internal exchange couplings of all twelve DTCs under the two operating configurations. The four activated DTCs exhibit a pronounced sign reversal in $g^\Delta/2\pi$, from approximately $-484$ to $+702~\mathrm{MHz}$, whereas the remaining eight DTCs retain comparatively small exchange coupling magnitudes of $0.7$--$2.4~\mathrm{MHz}$. The reconstructed internal interactions thus directly reflect the prescribed flux configurations of the coupler network.

Fig.~\ref{fig:bare_exchange_blocks}(b) further characterizes the exchange interactions between distinct DTCs. For the 22 pairs of DTC nodes located at common qubit endpoints, the coupling strengths exhibit a clear dependence on the relative orientation of the corresponding links. Orthogonally arranged DTCs exhibit exchange coupling magnitudes of approximately $18$--$26~\mathrm{MHz}$ in $g^\Delta/2\pi$, whereas collinearly arranged DTCs exhibit substantially weaker interactions of $7.6$--$8.6~\mathrm{MHz}$. This distinction is preserved across both operating configurations, illustrating how the reconstructed Hamiltonian captures geometry-dependent parasitic interactions beyond the intended connectivity of individual coupling elements.

Finally, the qubit--coupler sector exhibits a particularly direct correspondence with the physical connectivity of the circuit. As shown in Fig.~\ref{fig:bare_exchange_blocks}(c), for each of the 24 DTC transmon nodes, the strongest qubit--coupler exchange occurs with the qubit at its corresponding physical endpoint, with coupling strengths on the order of $100~\mathrm{MHz}$. The spatial structure of the reconstructed qubit--coupler interactions therefore closely follows the physical arrangement of the qubits and DTCs.

Taken together, the reconstructed interaction matrices capture not only the intended connectivity of the device but also the geometry-dependent hierarchy of parasitic interactions throughout the network. These results illustrate the capability of Y-EPR to translate a complex electromagnetic layout into a physically interpretable bare-mode Hamiltonian, complementing the effective qubit-subsystem description presented in Sec.~\ref{sec:grid_app}.

\clearpage
\end{appendices}

\begingroup
\interlinepenalty=10000 
\bibliography{sn-bibliography}
\endgroup

\end{document}